%% file: main.tex
\documentclass[letterpaper]{article} 
\usepackage{aaai2027}  
\usepackage[hyphens]{url}  
\usepackage{graphicx} 
\usepackage{natbib}  
\usepackage{caption} 
\usepackage{algorithm}
\usepackage{algorithmic}

\usepackage{newfloat}
\usepackage{listings}
\DeclareCaptionStyle{ruled}{labelfont=normalfont,labelsep=colon,strut=off} 
\floatstyle{ruled}
\newfloat{listing}{tb}{lst}{}
\floatname{listing}{Listing}

\usepackage{booktabs}
\usepackage{siunitx}

\usepackage{amsfonts}       
\usepackage{nicefrac}       
\usepackage{microtype}      
\usepackage{xcolor}         
\usepackage[table]{xcolor}
\usepackage{tikz}
\usetikzlibrary{positioning,arrows.meta}

\usepackage{amsmath}
\usepackage{amsthm}
\usepackage{amssymb}
\usepackage{stmaryrd}
\usepackage{tikz}
\usetikzlibrary{arrows.meta,positioning,calc}

\definecolor{stagefill}{RGB}{26,105,133}
\definecolor{stagetext}{RGB}{255,255,255}
\definecolor{edgecol}{RGB}{60,60,60}
\definecolor{centerline}{RGB}{120,120,120}

\newtheorem{theorem}{Theorem}
\newtheorem{proposition}{Proposition}
\theoremstyle{definition}
\newtheorem{definition}{Definition}

\newcommand{\players}{\mathcal{N}}          
\newcommand{\nplayers}{n}                     
\newcommand{\game}{\nu}                        
\newcommand{\reals}{\mathbb{R}}              
\newcommand{\sv}{\phi}                          
\newcommand{\svof}[1]{\sv_{#1}}              
\newcommand{\ddiff}{\Delta}                    
\newcommand{\ddiffof}[2]{\ddiff_{#1}(#2)}   
\newcommand{\pweight}{w}                        
\newcommand{\gin}[1]{\game^{+#1}}            
\newcommand{\gout}[1]{\game^{-#1}}           
\newcommand{\targets}{\mathcal{M}}           
\newcommand{\imgpatch}{\raisebox{-2pt}{\includegraphics[height=8pt]{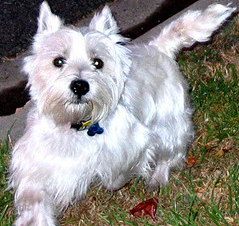}}}

\definecolor{blockgray}{gray}{0.90}

\title{Selective Shapley Interaction Quantification via Decomposition}
\author {
    Santo M.A.R. Thies\textsuperscript{\rm 1,\rm 2}\equalcontrib\corresponding,
    Patrick Kolpaczki\textsuperscript{\rm 1, \rm 2}\equalcontrib,
    Eyke Hüllermeier\textsuperscript{\rm 1, \rm 2, \rm 3}
}
\affiliations {
    \textsuperscript{\rm 1}LMU Munich\\
    \textsuperscript{\rm 2}Munich Center of Machine Learning (MCML)\\
    \textsuperscript{\rm 3}German Research Center for Artificial Intelligence (DFKI)\\
    s.thies@lmu.de, patrick.kolpaczki@lmu.de, eyke@lmu.de
}

\begin{document}

\maketitle

\begin{abstract}
    The game-theoretic concept of Shapley interactions quickly gained popularity in the field of machine learning as a tool to extend Shapley-based explanations.
    While feature attribution via the Shapley value is limited to determine the isolated influence of each feature on a model's prediction, richer explanations including Shapley interactions uncover how multiple features affect each other through synergies.
    Despite their popularity, both concepts suffer from computational intractability caused by the exponential complexity w.r.t.\ the number of involved features.
    The current literature predominantly offers approximation algorithms for estimating all Shapley interactions of a given order, e.g.\ all pairs or triples.
    However, in some applications it suffices to estimate only a few given Shapley interactions of interest precisely.
    We introduce this as the \emph{selective interaction approximation problem} and propose a methodological framework that can apply any Shapley value approximation algorithm to estimate Shapley interactions via a decomposition of the latter into the former.
    Our methodology recovers the empirical advantage of regression-based approaches while improving space complexity from quadratic to linear growth w.r.t.\ the feature number for constant numbers of selected interaction pairs, thus facilitating practical interaction explanations for large feature numbers.
\end{abstract}

\begin{links}
     \link{Code}{https://github.com/Advueu963/DecompSHAP}
\end{links}

\section{Introduction}

Feature attribution methods have become a central pillar of explainable artificial intelligence, rendering the decision-making of complex machine learning models understandable to human users \citep{Molnar.2022b}.
Among these, the Shapley value \citep{Shapley.1953} prevails as the most widespread mechanism to assign each feature a score that indicates its impact on the model's prediction 
\citep{Covert.2021b}.
Beneath its popularity lies the Shapley value's game-theoretic axiomatization which distinguishes it as the unique solution to fulfill desiderata \citep{Shapley.1953} that arguably capture fairness.
By treating features as players that can form coalitions in a cooperative game and relying on a value function that assigns each coalition a worth, the Shapley value calculates for each feature its average marginal contribution: the expected increase in worth when joining a random coalition.    

\noindent
The limitations of the Shapley value, as pointed out by \citet{Kumar.2021,Baniecki.2025b,Baniecki.2026}, have spurred the enrichment of feature explanations by accounting for synergies between features arising from mutual influence on the model.
Game theory offers, with Shapley interactions \citep{Grabisch.1999}, a formalism to express these synergies as an axiomatic extension of the Shapley value.
In particular, for any coalition of players, a real-valued Shapley interaction denotes the synergy between the players, where the coalition's size is referred to as the interaction order $k$, starting at singletons and continuing with pairs, triples, etc.
Thus, Shapley interactions have 
since been used for explanations between various types of entities, e.g.\ features of tabular data, tokens in NLP \citep{Fumagalli.2023}, text-image similarity of CLIP models \citep{Baniecki.2025b}, nodes in graph neural networks \citep{Muschalik.2025}, and hyperparameters in AutoML \citep{Wever.2026}.

Despite their axiomatic appeal, both quantities are exposed to a significant practical intractability.
Their computational complexity witnesses an exponential blow-up w.r.t.\ the number of players $n$, since all $2^n$ feasible coalitions must be taken into account. 
Faced with this drawback, the literature on approximation algorithms for the Shapley value and Shapley interactions has grown rapidly \citep{Kolpaczki.2026},
with new approaches typically developed for the Shapley value and then transferred to Shapley interactions.

\begin{figure}
    \centering
    \includegraphics[width=0.94\columnwidth]{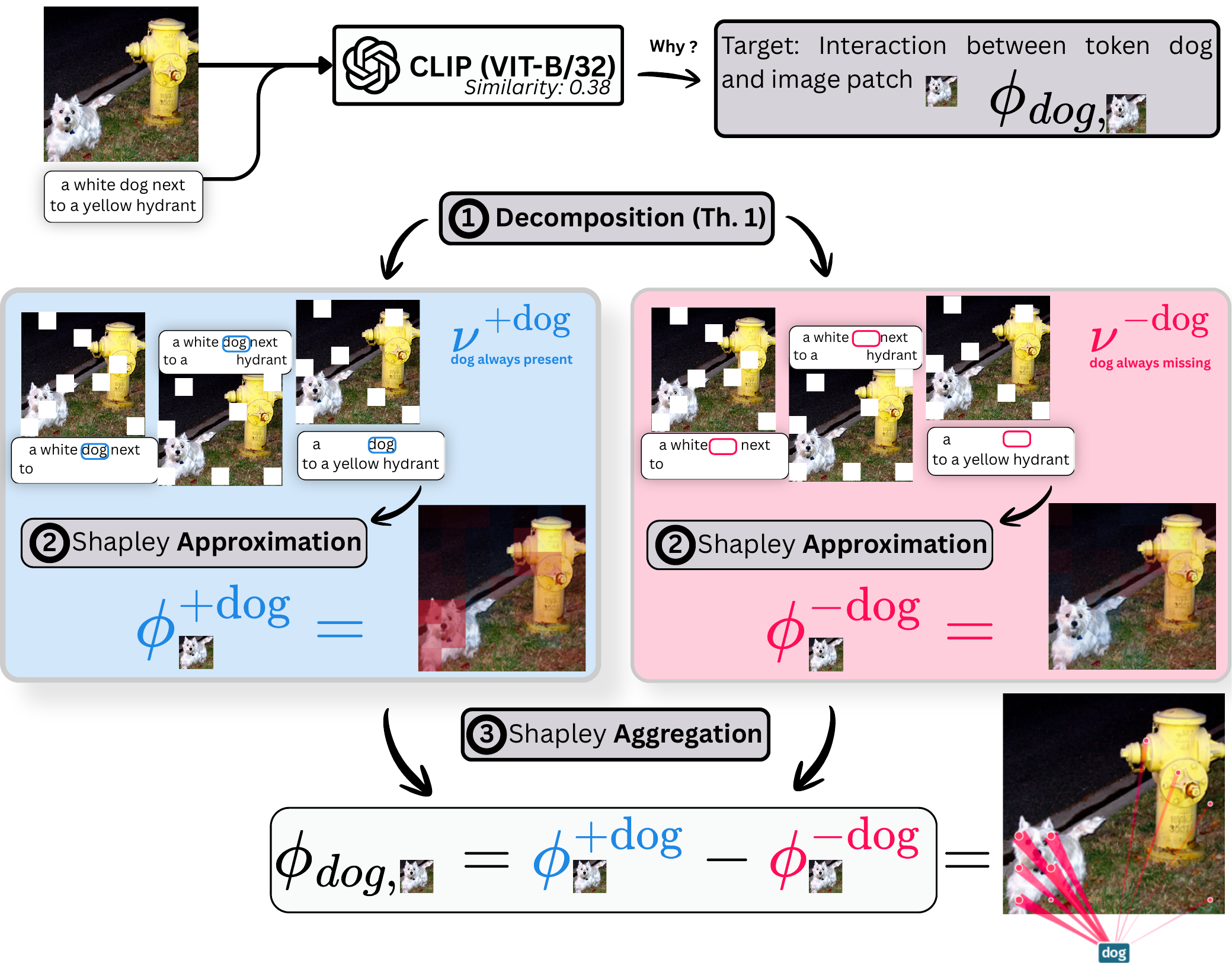}
\caption{
Explaining a CLIP similarity score, a user asks for a single interaction of
interest: the synergy $\phi_{\mathrm{dog},\,\imgpatch}$ between the token
\emph{dog} and the image patches containing the dog. Instead of estimating all interactions jointly, we \emph{decompose} the target into two sub-games in which \emph{dog} is forced in ($\nu^{+\mathrm{dog}}$) and forced out
($\nu^{-\mathrm{dog}}$), \emph{approximate} the Shapley values of each with any
off-the-shelf estimator, and \emph{aggregate} them back to the Shapley interaction of interest.}
\label{fig:dog-dog-interaction-figure}
\end{figure}

Remarkably, the literature almost solely considers the task of approximating all $n$ players' Shapley values or all $\binom{n}{k}$ Shapley interactions of a specified order $k$.
However, in practice, one might not be interested in all quadratically and cubically many interactions of pairs and triples, respectively.
Instead, it suffices to quantify $m \ll \binom{n}{k}$ interactions that are already specified to be of interest, which we term \emph{selective interaction approximation}.
This specification may arise from users with domain-knowledge or commonly observed patterns.
For instance, a user might want to know whether there exists a strong interaction between specific image patches and text inputs for explaining a CLIP model, which computes the similarity between the two \citep{Baniecki.2025b}.
Figure~\ref{fig:dog-dog-interaction-figure} depicts an example, 
investigating the interaction between the text token ``dog'' and the image patch~\imgpatch.
Similarly, a physician may examine the interaction of two specific patient attributes, needed for diagnosis or a systematic treatment plan.

Existing algorithms can naively be applied to the selective approximation problem by returning only the interactions of interest, yet they still approximate all remaining interactions and thus waste computational resources.
Such algorithms can be divided into three classes: (I) Monte Carlo methods, (II) methods that view interaction as the solution to an optimization problem, thus performing regression, and (III) those using surrogate models, such as trees, mimicking the true underlying model behavior, yet exhibiting more efficient Shapley computation.
These classes have their own weaknesses, revealing a gap when applied to the selective approximation problem.
Although Monte Carlo methods can be tailored to only sample for the $m$ interactions of interest, their empirical performance is inferior to regression methods \citep{Musco.2025,Fumagalli.2026a,Fumagalli.2026b}.
On the other hand, the regression methods construct an objective function that includes all $\Omega(\binom{n}{k})$ interactions up to the specified order $k$, making it impractical for high player numbers and orders due to space consumption.
Moreover, methods relying on surrogate models first require an appropriate choice of a fitting model class as not all classes can represent an arbitrary cooperative game faithfully.

We address the gap between performance and practicality by decomposing Shapley interactions into Shapley values and thus reduce the approximation of Shapley interactions to that of Shapley values.
This enables the use of regression methods for the Shapley value with linear space consumption, bypassing the burdensome space complexity of their interaction counterparts while retaining their empirical superiority.
\paragraph{Contribution:}
\begin{itemize}
    \item 
    We introduce the \emph{selective interaction approximation} problem in which predefined Shapley interactions are to be estimated precisely, capturing the case where practitioners are not interested in all interactions whose number scales exponentially with the order.
    \item 
    We propose \emph{Decompositional SHAP-IQ}: a framework to estimate Shapley interactions via reduction, in which any approximation algorithm for the Shapley value is~\mbox{applicable}.
    \item 
    We showcase in our experiments that the specific instances \emph{Decomp-LeverageSHAP} and \emph{Decomp-OddSHAP} of our framework achieve approximation accuracy superior to the state of the art, while maintaining space complexity in $O(nm)$ for pairs.
\end{itemize}


\section{Cooperative Games and Shapley Interactions}
\label{sec:background}

\paragraph{Notation.}
We write lower-case letters for subset sizes ($s := |S|$), abbreviate $\{i\}$ by
$i$ and $\{i,j\}$ by $ij$.

We consider cooperative games consisting of a set of $\nplayers$ \emph{players} $\players := \{1,\dots,\nplayers\}$ and a \emph{value function} $\game : \mathcal{P}(\players) \to \reals$ that assigns a payout
$\game(S)$ to every coalition $S \subseteq \players$.
Typically, one assumes $\game(\emptyset) = 0$ without loss of generality.
In this work we focus on local interpretability, where $\game$ is a model's real-valued prediction and the players are input features of a single input point.
Concretely, $\game(S)$ is the prediction of the model when only the features in $S$ are present \citep{Lundberg.2017}.
%
A central question is how to attribute the total payout $\game(\players)$ to the players, such that the attribution reflects how much each player contributes to the achieved payout.
Notably four axioms are commonly accepted as desirable properties of a fair attribution: \emph{linearity}, \emph{symmetry}, \emph{dummy}, and \emph{efficiency}.
The unique attribution that satisfies these axioms is the \emph{Shapley value} \citep{Shapley.1953}. 
\begin{definition}
    For any cooperative game $(\players, \game)$ the Shapley value \citep{Shapley.1953} of each player $i \in \players$ is given by
    \begin{equation*}
        \svof{i} := \sum_{S \subseteq \players \setminus i} \frac{1}{\nplayers \binom{\nplayers-1}{s}} \, \ddiffof{i}{S} \, ,
    \end{equation*}
    with \emph{marginal contributions} $\ddiffof{i}{S} := \game(S \cup i) - \game(S)$.
\end{definition}
\noindent
In particular, the Shapley value fulfills efficiency by $\sum_{i \in \players} \svof{i} = \game(\players)$, i.e., the total payout is partitioned among the players.
Whilst the Shapley value is the unique attribution fulfilling these axioms, the semivalue \citep{Dubey.1981} generalizes it with arbitrary weights $\pweight_{\nplayers,s}^{(1)} \geq 0$:
\begin{equation}
    I_i := \sum_{S \subseteq \players \setminus i} \pweight_{\nplayers,s}^{(1)} \, \ddiffof{i}{S} \, ,
\end{equation}
where it holds $\sum_{s=0}^{\nplayers-1} \binom{\nplayers-1}{s} \pweight_{\nplayers,s}^{(1)} = 1$.
The Shapley value is recovered for $\pweight_{\nplayers,s}^{(1)} = \frac{1}{\nplayers \binom{\nplayers-1}{s}}$ and the Banzhaf value \citep{Banzhaf.1964} for $\pweight_{\nplayers,s}^{(1)} = \frac{1}{2^{\nplayers-1}}$ which does not satisfy efficiency.

Despite feature attributions through semivalues being frequently used \citep{Covert.2021b}, they fail to express the effect of players acting jointly \citep{Kumar.2021,Baniecki.2025b,Baniecki.2026}.
In particular, two players $i$ and $j$ may have a strong interaction if they are synergistic (e.g., a right hand glove $i$ and left hand glove $j$), or a weak interaction if they are redundant (e.g., two left hand gloves $i$ and $j$).
\citet{Grabisch.1999} generalize the Shapley value axiomatically to the \emph{Shapley interaction index} (SII) which attributes effects of sets $K \subseteq \players$, with $k := |K|$ being the \emph{interaction order}.
\begin{definition}
    For any cooperative game $(\players, \game)$ the Shapley interaction index \citep{Grabisch.1999} assigns to each $K \subseteq \players$ the interaction
    \begin{equation*}
        \phi_K := \sum\limits_{S \subseteq \players \setminus K} \frac{1}{(n-k+1)\binom{n-k}{s}} \, \ddiffof{K}{S} \, ,
    \end{equation*}
    where $\ddiffof{K}{S} := \sum_{T \subseteq K} (-1)^{k-|T|} \, \game(S \cup T)$ is the \emph{discrete derivative} of $K$ at $S$. 
\end{definition}
\noindent
Further, extensions of the generic semivalue to interactions are captured by the class of cardinal interactions \citep{Fujimoto.2006} with arbitrary weights:
\begin{equation} \label{eq:shapley_interaction}
    I_K := \sum_{S \subseteq \players \setminus K} \pweight_{\nplayers,s}^{(k)} \, \ddiffof{K}{S} \, ,
\end{equation}
Well-known interaction indices are obtained by the weights $\pweight_{\nplayers,s}^{(k)} = \frac{1}{(\nplayers-k+1) \binom{\nplayers-k}{s}}$ for the SII and $\pweight_{\nplayers,s}^{(k)} = \frac{1}{2^{\nplayers-k}}$ for the Banzhaf interaction index (BII), which are generalizations of their single attribution counterparts, i.e.\ they subsume these for $k=1$ \cite{Grabisch.1999}.

\section{Approximation Algorithms for the Shapley Value and Shapley Interactions}
\label{sec:related}

Calculating Shapley values and interactions exactly is in general computationally intractable, as their formulas entail the entire powerset of $\players$ and thus the number of all coalitions to be evaluated grows exponentially with $\nplayers$.
Faced with this burden, a rich body of work is dedicated to approximating these quantities, most notably in the context of machine learning interpretability to render Shapley-based explanations computationally feasible.
We revisit these briefly for both quantities, since methods for Shapley interactions transfer approximation approaches for the Shapley value to higher~order.

\subsection{Monte Carlo Methods}
\label{subsec:montecarlo}
Monte Carlo based methods build the first pillar of approximation techniques by interpreting the Shapley value as an expectation over random coalitions and estimate it by sampling.
The simplest, Permutation sampling \citep{Castro.2009}, averages each player's marginal contributions over random permutations of $\players$.
\citet{Sundararajan.2020, Tsai.2022} extend this permutation-based approach to extract discrete derivatives and estimate interactions. 
Since each collected marginal contribution $\ddiffof{i}{S}$ is only usable for the estimate $\hat\phi_i$ of $\phi_i$, methods such as SHAP-IQ \citep{Fumagalli.2023} and Stratified SVARM \citep{Kolpaczki.2024a} following the maximum sample reuse principle (MSRP) \citep{Wang.2023} use each sampled coalition to update all players' estimates simultaneously, thus increasing the efficiency of costly collected information.
The analogous difficulty arises for collected discrete derivatives, with each $\ddiffof{K}{S}$ being only informative for the estimate $\hat\phi_K$.
Hence, the extensions SHAP-IQ and SVARM-IQ \citep{Kolpaczki.2024b} of the methods mentioned above transfer the MSRP to interaction.
In principle, they rely on the following interaction \mbox{representation}:
\begin{equation}
    \phi_K = \sum\limits_{S \subseteq \players} (-1)^{k-|S \cap K|} \frac{1}{(\nplayers-k+1)\binom{\nplayers-k}{|S \setminus K|}} \, \game(S) \, , 
\end{equation}
which departs from discrete derivatives to establish a weighted mean of coalition values.
SVARM-IQ applies stratification as a variance reduction technique and pays with a space complexity of $\mathcal{O}(2^k \nplayers \binom{\nplayers}{k})$ compared to SHAP-IQ with $\mathcal{O}(\binom{n}{k})$, where $\binom{\nplayers}{k}$ is the number of all interactions of order $k$.

\subsection{Weighted Least Squares Approaches}
\label{subsec:regression}
Another widely used class are regression-based methods, which
solve a weighted least squares problem
to fit a value function on a set of sampled coalitions.
Their design guarantees the regression coefficients to capture the desired Shapley values or interactions if all $S \subseteq \players$ are observed, justifying these methods conceptually.
This paradigm is based on the results of \citet{Charnes.1988}, showing that the Shapley values emerge from fitting a linear regression model:
\begin{equation} \label{eq:Charnes}
    \arg\min_{\hat\phi \in \reals^n} \sum\limits_{S \in \mathcal{P}(\players) \setminus \{\emptyset, \players\}} \frac{1}{\binom{\nplayers-2}{s-1}} \left( \game(S) - \sum_{i \in S} \hat\phi_i \right)^2
\end{equation}
such that $\sum_{i \in \players} \hat\phi_i = \game(\players)$.
\noindent
However, this formulation only redirects the burden of the exponential blow-up to the construction of the objective that entails $2^{\nplayers}-2$ coalitions.
Hence, the objective itself requires to be estimated.
The popular method KernelSHAP \citep{Lundberg.2017} approximates Equation~(\ref{eq:Charnes}) with sampled coalitions $\mathcal{S} \subseteq \mathcal{P}(\players) \setminus \{\emptyset, \players\}$, subject to the same constraint, and returns fitted coefficients $\hat\phi$ as estimates for the game's Shapley values.
The approximation of Equation~(\ref{eq:Charnes}) can then be solved with space consumption $O(n|\mathcal{S}|)$.
Recently, KernelSHAP has inspired 
works which continue its line of thought.
\citet{Musco.2025} show that using leverage scores as sampling weights of the coalitions improves approximation quality, resulting in LeverageSHAP.
PolySHAP \citep{Fumagalli.2026a} applies polynomial regression to capture non-linearities in $\game$, similar to SVA$k_{\text{ADD}}$ \citep{Pelegrina.2026}.
Lastly, OddSHAP \citep{Fumagalli.2026b} extends the insights of \citet{Fumagalli.2026a}, that the Shapley value can be obtained by only the odd components of $\game$. 
Extensions to interactions include KernelSHAP-IQ \citep{Fumagalli.2024} which expands the weighted least squares formulation of KernelSHAP provably to the second-order SII.
Thus, 
second-order interactions are the solution to a weighted least squares problem that builds on the residuals obtained from fitting first-order Shapley values as in Equation~(\ref{eq:Charnes}).
Analogously, coalitions $\mathcal{S}$ are sampled to construct an approximated objective and solve it to retrieve the fitted coefficients as estimates.
Further, \citet{Fumagalli.2024} conjecture similar characterizations of interactions of order $k \geq 3$ and beyond via stacking on the previous optimization problem of lower order $k-1$, and provide empirical evidence.
Despite its theoretical soundness, KernelSHAP-IQ includes all interactions of order $1$ to $k$ in its objective, causing memory consumption
of $\Omega(\nplayers^2 + n|\mathcal{S}|)$ already for pairs.
Approximations for $k \geq 3$ and high $\nplayers$ become nearly futile, as the number of estimates to be maintained is at least $\binom{n}{k}$.

\subsection{Approximation through Surrogate Models}
\label{subsec:surrogate}
The third class 
are surrogate-based methods, which learn a surrogate model $\hat\game \approx \nu$ 
and compute its Shapley values or interactions 
instead of those of $\game$.
The model-class of $\hat\game$ is chosen to enable efficient (polynomial-time) computation of the desired quantities.
ProxySPEX \citep{Butler.2025} 
reads the most impactful interactions off a tree-based surrogate,
enabling their 
estimation in large feature spaces, as used by LLMs.
RegressionMSR \citep{Witter.2025} leverages the linearity of semivalues to learn a surrogate model and adjust the residual $\game - \hat\game$ to ensure that the obtained estimates converge to the true semivalues.
ShaplEIG \citep{Rundel.2026} uses a (noise-free) Gaussian process, 
which converges without residual adjustment, and refines the sampling strategy, selecting coalitions where the surrogate is most uncertain. 
ProxySHAP \citep{Thies.2026} generalizes surrogate-based methods to interactions, extending the work of \citet{Witter.2025}.
The limitation of above methods is that the quality depends on the choice of the surrogate model, which may not be able to perfectly approximate $\game$.
Whilst one mitigation of this is to adjust the residual, it has been shown to be unstable for larger player regimes \citep{Thies.2026}.

\section{Decompositional SHAP-IQ for Selective Interaction Approximation}
\label{sec:method}

Approximation algorithms for the Shapley value are typically judged by the precision of their estimate $\hat\phi$ of the entire vector $\phi$ of all $n$ players' Shapley values.
Not only the algorithms' methodologies but also this goal has been carried over to the task of estimating Shapley interactions.
In particular, the aforementioned methods are designed to estimate all $\binom{n}{k}$ interactions for a given order $k$.
However, we contest the stiffening towards this exhaustive approximation objective.
Instead, we recognize the opportunity to only estimate preselected interactions of interest, giving room to tailor algorithms towards this refined goal, eventually saving costly computational resources compared to their oblivious counterparts in the literature.
In the following, we present the resulting new approximation problem and our framework \emph{Decompositional SHAP-IQ} to estimate selected interactions.

\subsection{Selective Interaction Approximation}

We introduce the \emph{selective interaction approximation problem} in which preselected interactions are to be estimated precisely.
More precisely, given a cooperative game $(\players, \game)$ and a set of $m$ many \emph{target coalitions} $\mathcal{M} \subseteq \mathcal{P}(\players) \setminus \emptyset$, an approximation algorithm $\mathcal{A}$ is tasked to return an estimate $\hat{I}_K$ of the \emph{target interaction} $I_K$ for each $K \in \mathcal{M}$.
We deliberately do not specify the concrete interaction index to maintain generality since the specific weights of the index (see Equation~(\ref{eq:shapley_interaction})) can be provided in addition.
The coalitions in $\mathcal{M}$ are not restricted to be of the same order $k$, any subset of the powerset is feasible.
Most works in the literature for the non-selective problem investigate
the precision of $\mathcal{A}$'s estimates depending on the number of coalitions that $\mathcal{A}$ is allowed to sample, often referred to as the budget $B$.
This is analogously applicable to our setting with an error measure $\rho(I_K, \hat{I}_K) \geq 0$ whose expected average error over all $K \in \mathcal{M}$ is to be minimized.

\subsection{Decomposition into Shapley Values}
\label{sec:decomposition}

Our method rests on a decomposition that expresses Shapley interaction recursively in terms of its next lower-order interaction, evaluated on 
sub-games, ending in the first order Shapley values.
For any player $j$, let $(\mathcal{N}^{-j}, \gin{j}$) denote the sub-game of $(\mathcal{N}, \game)$ in which $j$ is forced into every coalition, i.e.\ $\mathcal{N}^{-j} := \mathcal{N} \setminus j$ and $\gin{j}(S) := \game(S \cup j)$ for $S \in \mathcal{P}(\mathcal{N}^{-j})$, and $(\mathcal{N}^{-j},\gout{j})$ the sub-game in which $j$ is forced out, i.e.\ $\gout{j}(S) := \game(S \setminus j)$.
The interactions of any $K \subseteq \mathcal{N}^{-j}$ for the respective sub-games are denoted by $I_{K}^{+j}$ and $I_{K}^{-j}$. 
We begin with the case of $k=2$ and disassemble the pairwise interaction $I_{i,j}$ of two players $i$ and $j$ into the first-order semivalues of the index $I$.
One can easily show that $I_{i,j}$ can be expressed as the difference between the two semivalues of one player in the forced in and forced out sub-game.
Thus, we essentially recover the recursive axiom for interaction indices by \citet{Grabisch.1999}.
\begin{proposition}[Pairwise decomposition]
\label{prop:pairwise}
For any cooperative game $(\players,\game)$, pair $\{i,j\} \subseteq \players$, and interaction index $I$ with weights $w_{n,s}^{(2)} = w_{n-1,s}^{(1)}$ holds
\begin{equation*}
    I_{ij} = I_i^{+j} - I_i^{-j} = I_j^{+i} - I_j^{-i} \, .
\end{equation*}
\end{proposition}
\noindent
See Appendix~\ref{sec:proofs} for all proofs.
We distinguish between the choice of the \textit{pivot player} $j$, which forms the basis for the two sub-games with $\gin{j}$ and $\gout{j}$, and the \textit{read-out player} $i$, whose semivalue is read off $I_{i}^{+j}, I_{i}^{-j}$.
\begin{algorithm}[t]
\caption{Greedy Pivot Selection for Full Coverage}
\label{alg:greedy-pivot-selection}
\begin{algorithmic}[1]
\REQUIRE Target set $\mathcal{M}$, candidates $\mathcal{L}=\cup_{K\in\mathcal{M}}\{K\setminus\{i\}:i\in K\}$, incidence map $\Gamma(U)\subseteq\mathcal{M}$
\ENSURE Selected pivots $S\subseteq\mathcal{L}$ such that $\bigcup_{U\in S}\Gamma(U)=\mathcal{M}$
\STATE $S \gets \emptyset$
\STATE $\mathcal{U} \gets \mathcal{M}$ \COMMENT{uncovered targets}
\WHILE{$\mathcal{U} \neq \emptyset$}
    \STATE $U^{\star} \gets \arg\max\limits_{U\in\mathcal{L}\setminus S} |\Gamma(U) \cap \mathcal{U}|$
    \IF{$|\Gamma(U^{\star}) \cap \mathcal{U}| = 0$}
        \STATE \textbf{break} \COMMENT{no feasible full cover with remaining pivots}
    \ENDIF
    \STATE $S \gets S \cup \{U^{\star}\}$
    \STATE $\mathcal{U} \gets \mathcal{U} \setminus \Gamma(U^{\star})$
\ENDWHILE
\RETURN $S$
\end{algorithmic}
\end{algorithm}
Next, we show that the decomposition, effectively a reduction of interaction order, is of recursive nature and applicable at any $k \geq 2$, mirroring the result of \citet{Fujimoto.2006}.
\begin{proposition}[Recursive decomposition]
\label{prop:recursive}
For any cooperative game $(\players, \game)$, coalition $K \subseteq \players$ with $k \geq 2$, any $i \in K$, and any interaction index $I$ with $w_{n,s}^{(k)} = w_{n-1,s}^{(k-1)}$ holds
\begin{equation*}
    I_K = I_{K \setminus i}^{+i} - I_{K \setminus i}^{-i} \, .
\end{equation*}
\end{proposition}
\noindent
Here, the pivot player can be chosen as any $i \in K$, resulting in two read-out interactions of $K \setminus i$.
Unfolding the recursion down to order $1$ expresses $I_K$ as a signed sum of first-order
semivalues of any read-out player $i \in K$. 
Hence, $k-1$ many pivot players $K \setminus i$ are chosen.
For each $T \subseteq K \setminus i$ a sub-game $(\mathcal{N}^{-K \setminus i}, \nu^{+T,-K \setminus (T \cup i)})$, with all players in $T$ forced in and all others $K \setminus (T \cup i)$ forced out and semivalues $I^{+T,-K \setminus (T \cup i)}$, is formed, resulting in $2^{k-1}$ sub-games.
\begin{theorem}[Closed-form decomposition]
\label{thm:closed-form}
For any cooperative game $(\players, \game)$, coalition $K \subseteq \players$ with $k \geq 2$, any $i \in K$, and interaction index $I$ with weights $w_{n,s}^{(k')} = w_{n-1,s}^{(k'-1)}$ for all $ 2 \leq k' \leq k$ holds
\begin{equation*}
    I_K = \sum\limits_{T \subseteq K \setminus i} (-1)^{k-|T|-1}
    \cdot I_{i}^{+T ,\, -K \setminus (T \cup i)} \, .
\end{equation*}
\end{theorem}
\noindent
Notably, popular indices such as the SII and BII satisfy the condition on the weights.
In contrast to Theorem~2 by \citet{Kolpaczki.2026b}, our representation aggregates the Shapley interaction directly from the involved Shapley values instead of their contained marginal contributions. 
Given our new representation of interaction by Theorem~\ref{thm:closed-form}, our method \emph{Decompositional SHAP-IQ} estimates target interactions by delegating the approximation task to algorithms for their semivalues and aggregates the estimated semivalues back to an interaction.
Specifically for the SII we approximate Shapley values by applying any algorithm $\mathcal{A}_{\text{SV}}$ and name the resulting algorithm for interaction \texttt{Decomp-}$\mathcal{A}_{\text{SV}}$.
The delegation causes \texttt{Decomp-}$\mathcal{A}_{\text{SV}}$ to inherit properties from $\mathcal{A}_{\text{SV}}$, for example \texttt{Decomp-KernelSHAP} is to the best of our knowledge the first regression method to consistently estimate the SII of any order.
Consistency has been shown for $k \leq 2$ and conjectured for $k \geq 3$ for KernelSHAP-IQ by \citet{Fumagalli.2024}.
For a single target interaction $K$, our framework maintains only $2^{k-1}(n-k+1)$ estimates, reducing the impact of $n$ on space complexity and increasing practicality for pairs and triples.  
\begin{figure}[t]
    \centering
    \includegraphics[width=0.87\columnwidth]{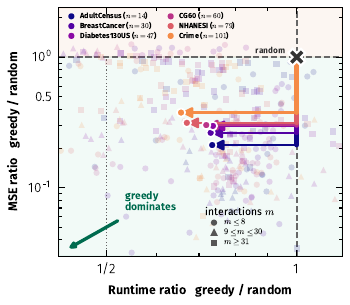}
    \caption{Greedy Pareto-dominates random pivot selection. In greedy/random
    ratio space 
    the random baseline is the point $(1,1)$; each arrow
    leaves it dropping in error, then moving left in runtime to a dataset's
    average 
    point, any point below-left of $(1,1)$ is faster
    \emph{and} more accurate. Faint markers are individual $(\text{method},m)$
    configurations, shaped by the interaction count $m$. Every dataset's arrow
    lands 
    in the dominance region, at $3$--$4\times$
    lower error for $25$--$33\%$ less runtime.
    }
    \label{fig:pivot-dominance}
\end{figure}
%


\begin{figure*}[t]
    \centering
    \hfill\includegraphics[width=0.99\textwidth]{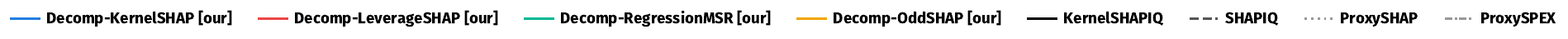}\\[-0.6ex]
    \includegraphics[width=\textwidth]{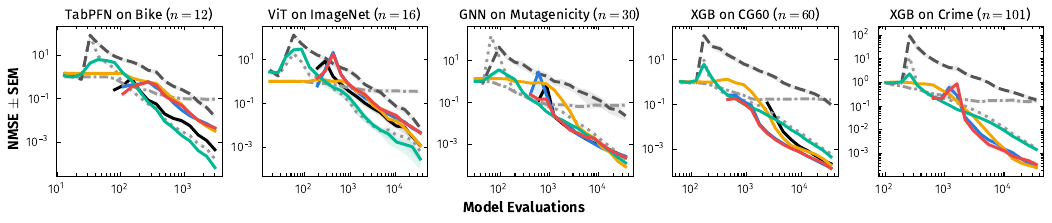}
    \caption{Approximation quality (NMSE $\pm$ standard error, lower is better) versus
    number of model evaluations on five feature-attribution games (Appendix~\ref{app:datasets} for details).
    Each Decomp estimator is drawn at its empirically best sampling strategy (see Appendix~\ref{app:sampling-ablation}). 
    For completeness, the full grid of results is shown in  Appendix~\ref{app:exp-further-results}.
   }
    \label{fig:budget-nmse-grid}
\end{figure*}

\subsection{Pivot Player Selection as Set Cover Problem}
Theorem~\ref{thm:closed-form} allows any choice of pivot players $K \setminus i$.
However, not all choices are equally useful.
The number of semivalues to compute $I_K$ might remain $2^{k-1}$, but we can exploit the fact that regression methods such as KernelSHAP \citep{Lundberg.2017} and LeverageSHAP \citep{Musco.2025} estimate all players' Shapley values of a given game, and not only that of the read-out player $i$. 
This facilitates the opportunity to choose pivot players such that multiple target interactions share their needed read-out Shapley values in the same sub-games, reducing the number of running sub-games to be solved and thus saving computational costs.
Consider for example the case of $\mathcal{M} = \{\{i,j\},\{i,\ell\}\}$.
Choosing the representations $I_{i,j} = I_j^{+i} - I_j^{-i}$ and $I_{i\ell} = I_{\ell}^{+i} - I_{\ell}^{-i}$, allows to extract the four semivalues from only two sub-games: $I_j^{+i}$, $I_{\ell}^{+i}$ from $(\players^{-i},\nu^{+i})$ and $I_j^{-i}$, $I_{\ell}^{-i}$ from $(\players^{-i},\nu^{-i})$, instead of constructing four sub-games.

Upon closer inspection of this arising optimization problem, finding the optimal pivot players for each target interaction can be viewed as a \emph{Set Cover problem}, which we consider for the case that $\mathcal{M}$ contains only targets of the same order $k$.
In Set Cover, we are given a universe of elements, here $\mathcal{M}$, and a collection of sets whose union equals $\mathcal{M}$.
The goal is to identify the smallest sub-collection of sets that covers all elements in the universe.
We denote the set of all possible running-games of order $k-1$ for each $K \in \mathcal{M}$ as
\[
\mathcal{L}
=
\bigcup_{K \in \mathcal{M}}
\left\{T \subset K \;:\; |T|=|K|-1\right\} .
\]
As such, $\mathcal{L}$ contains all possible pivot players for each target interaction $K \in \mathcal{M}$, and we can construct a bipartite graph $G=(\mathcal{L},\mathcal{M},E)$ with left nodes $\mathcal{L}$, right nodes $\mathcal{M}$, and edges $E$ defined by the incidence relation
\[
(T,K) \in E
\quad\Longleftrightarrow\quad
T \subset K \land (|T| = |K| - 1).
\]
Selecting a node $U \in \mathcal{L}$ corresponds to solving one lower-order estimation task,
which can be reused for all adjacent targets via the incidence map $\Gamma(T):=\{K\in\mathcal{M}:(T,K)\in E\}$.
Our goal is to find the smallest subset of left nodes that covers all targets, i.e.,
\[
\min_{S\subseteq\mathcal{L}} |S|
\quad\text{s.t.}\quad
\bigcup_{T\in S}\Gamma(T)=\mathcal{M}.
\]
An exact solution is formulated as a binary linear program:
\[
\min_{x\in\{0,1\}^{|\mathcal{L}|}}\; \sum_{T\in\mathcal{L}} x_T
\quad\text{s.t.}\quad
\sum_{T\in\mathcal{L}:\,T\subset K} x_T \ge 1
\;\;\forall K\in\mathcal{M},
\]
where $x_T=1$ indicates that left node $T$ is selected as a pivot task.
Since finding the set cover is NP-hard \citep{Karp.1972}, we solve it approximately via greedy selection. 
Greedy selection is the best-possible polynomial time algorithm with an $\ln m +1$ approximation bound for the set cover problem \citep{Slavik.1996,Dinur.2014}.
Thus, we find it to be a principled choice.
Its runtime is linear in $m$ and $k$ and thus negligible.
Algorithm~\ref{alg:greedy-pivot-selection} iteratively selects the left node with the largest marginal gain in coverage, i.e., the one that covers the most uncovered targets.
We refer to Appendix~\ref{app:greedy-algorithm} for further details and an example.
Intuitively, one might instead choose each target's pivot uniformly at random.
Both rules recover the exact interactions at full budget, but the greedy cover
consolidates the targets onto fewer shared pivots, and hence fewer sub-games.
Figure~\ref{fig:pivot-dominance} shows the empirical consequence across six datasets: 
greedy \emph{Pareto-dominates} the random
choice on the average of every dataset, attaining a geometric-mean error ratio
of $0.15$--$0.40$ at $25$--$33\%$ less runtime, and strictly dominates on
$81\%$ of the individual $(\text{method},m)$ configurations (full sweep in
Appendix~\ref{app:greedy-selection}).

\paragraph{Complexity.} 
The pivot selection adds negligible overhead compared to the model evaluations.
Generating the drop-one candidates and deduplicating them via hashing takes $\mathcal{O}(k^2 m)$ time, as each of the $\sum\nolimits_{K \in \mathcal{M}} |K| = km$ candidates is a set of size $k-1$.
The incidence map then has $|E| = km$ edges, and $|L| \leq km$.
A straightforward greedy implementation that recomputes all marginal gains in each of its at most $m$ iterations costs $O(km^2)$ time.
With a bucket queue over the marginal gains, which only updates the candidates of a target once it becomes covered, greedy runs in $\mathcal{O}(|E|) = \mathcal{O}(km)$ time \citep{Cormen.2009}.
Memory is dominated by the incidence map, requiring $\mathcal{O}(|E| + |L| + m) =  \mathcal{O}(km)$ space.

\subsection{Sampling Strategies}
Whilst the greedy approach 
tackles pivot selection, it does not address the question of how to sample coalitions for the semivalue approximators on the sub-games.
Naively, one can envision a central sampler on $\mathcal{P}(\players)$ which 
assigns sampled coalitions to fitting sub-games.
We denote this as the \emph{global} sampling strategy, which maximizes the sharing of coalitions across sub-games.
Yet, this comes with the downside of destroying paired sampling, i.e.\ a coalition $S$ and its complement, which has been shown to be greatly beneficial for Shapley value approximation \citep{Covert.2021}.
Another strategy is therefore to sample coalitions independently for each sub-game, which preserves the paired structure but does not allow sharing coalitions across sub-games.
We call this the \emph{per-target} sampling strategy.
We investigate the impact of the chosen strategy for each Shapley value approximator in Appendix~\ref{app:sampling-ablation}. 

\section{Experiments}
We evaluate the estimators instantiated from our framework (prefixed \emph{Decomp-}) 
against the joint-interaction baselines on the SII along three axes:
\emph{approximation quality} across sample budgets, the \emph{regime} of player and target
counts in which the decomposition pays off, and
\emph{runtime and memory} consumption.
For readability, the main figures include only the strongest methods, namely our \texttt{Decomp-KernelSHAP}, \texttt{Decomp-LeverageSHAP}, \texttt{Decomp-RegressionMSR} and \texttt{Decomp-OddSHAP}, as well as the joint baselines \texttt{KernelSHAP-IQ} \citep{Fumagalli.2024}, \texttt{SHAP-IQ} \citep{Fumagalli.2023}, \texttt{ProxySHAP} \citep{Thies.2026}, and \texttt{ProxySPEX} \citep{Butler.2025}.
For a fair comparison w.r.t.\ space and runtime, the Monte Carlo baselines are adjusted to only maintain the estimates necessary for target interactions.
In total, we evaluate 20 tabular games, in each of which an XGBoost model 
is explained, complemented by feature-attribution games on three model classes: TabPFN \citep{Grinsztajn.2026}, ViT image classifier \citep{Dosovitskiy.2021}, and graph neural network (GNN) \citep{Xu.2019}.
We conduct 30 local explanations per game; the target set $\targets$ consists of 10 interactions of order $k=2,3,4$ with the largest ground-truth magnitude as a proxy for user-specified targets.
For each experiment, we use 20 logarithmically spaced budgets of up to 35,000 model evaluations,
and errors are measured as NMSE against the exact ground truth. 
Appendix~\ref{app:experimental-setup} provides details on the setup, baselines and datasets, 
Appendix~\ref{app:exp-further-results} the complete results.

\paragraph{Approximation Quality.}
\label{sec:exp-quality}
Figure~\ref{fig:budget-nmse-grid} reports the approximation quality for the top-10 pairwise interactions in each of the five games against the sample budget (see Figure~\ref{fig:sii-grid} for the complete overview). For $n \leq 16$, the baselines outperform most decomposition techniques, except for \texttt{Decomp-RegressionMSR}, which matches the best baseline.~For $n \geq 30$, the decompositions consistently outperform the baselines, with \texttt{Decomp-LeverageSHAP} and \texttt{Decomp-OddSHAP} often performing best. Moreover, the \texttt{Decomp} regression methods already yield estimates at budgets where \texttt{KernelSHAP-IQ} is not yet applicable.

\begin{figure}[t]
    \centering
    \includegraphics[width=0.98\columnwidth]{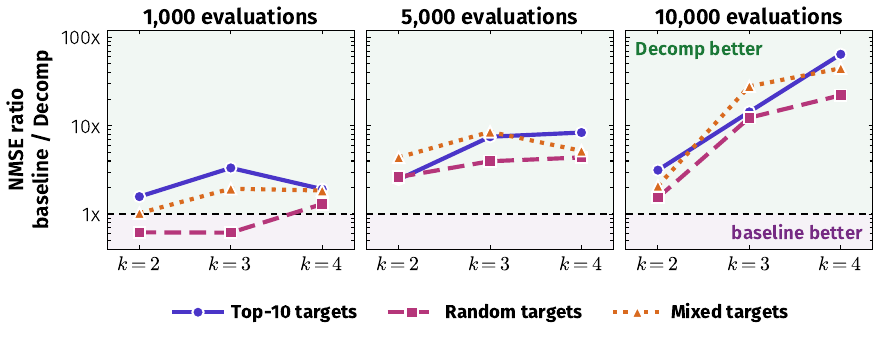}
    \caption{
    Ratio of the median NMSE of the best baseline to that of the best \texttt{Decomp} estimator over six datasets, for interaction orders $k=2,3,4$ and for top-10, random, and mixed target sets at three budgets. Ratios above $1$ favor the decomposition. See Appendix~\ref{app:datasets} for details.
    }
    \label{fig:gap-ratio}
\end{figure}

\paragraph{Higher Orders and Target Choice.}
\label{sec:exp-order}
Figure~\ref{fig:gap-ratio} extends the comparison to interactions of order $k=3$ and $k=4$, and different target sets, such as 10 randomly drawn non-zero interactions (\emph{random}) and five of the top-10 together with five drawn uniformly (\emph{mixed}).
For each setting, we report the ratio between the median NMSE of the best baseline and that of the best \texttt{Decomp} estimator over six datasets.
We find that the advantage of the decomposition increases with budget, reaching factors of 22 to 64 for $k=4$.
The baselines are only ahead at 1,000 evaluations for random targets.

\paragraph{Regime of the Decompositional Framework.}
\label{sec:exp-regime}

\begin{figure}[t]
    \centering
    \includegraphics[width=0.98\columnwidth]{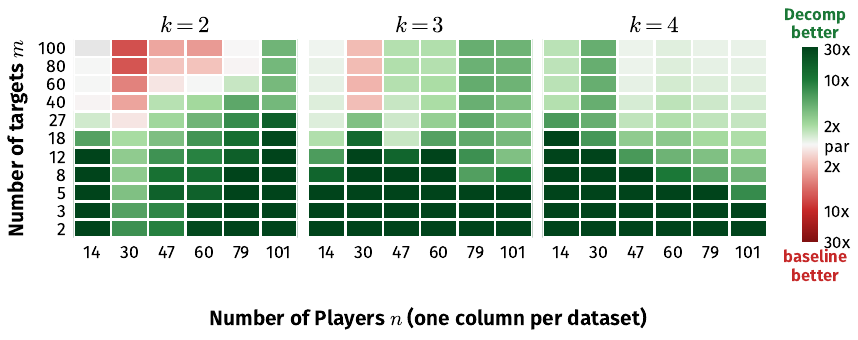}
    \caption{
     Accuracy of the best \texttt{Decomp} estimator relative to the best baseline at a fixed budget of 5,000 model evaluations, for interaction orders $k=2,3,4$, over the number of target interactions $m$ (rows) and six datasets spanning $n=14$ to 101 players (columns).
     Green indicates the decomposition is more accurate than the baseline; red tiles indicate where the baseline is better.
     See Appendix~\ref{app:datasets} for details.
    }
    \label{fig:regime-curves}
\end{figure}

Figure~\ref{fig:regime-curves} compares the best \texttt{Decomp} estimator with the best baseline at a fixed budget of 5,000 model evaluations, as the number of target interactions $m$ grows, for six datasets spanning $\nplayers=14$ up to 101 players and for orders $k=2,3,4$.
Two distinct conclusions can be drawn.
First, for a fixed number of targets $m$, the decomposition tends to become more beneficial as $n$ increases.
Second, for a fixed player count $n$, the advantage of the decomposition diminishes as $m$ grows, yet it persists even for 100 interactions on \textsc{Crime}.
For pairwise interactions, the baselines are ahead only for many targets on the smaller games, and, for higher orders, the decomposition is more accurate in 62 of the 66 combinations for $k=3$ and in all 66 combinations for $k=4$.
Overall, the decomposition framework is most beneficial for small $m$ relative to $\nplayers$.

\begin{figure}[t]
    \centering
    \includegraphics[width=0.98\columnwidth]{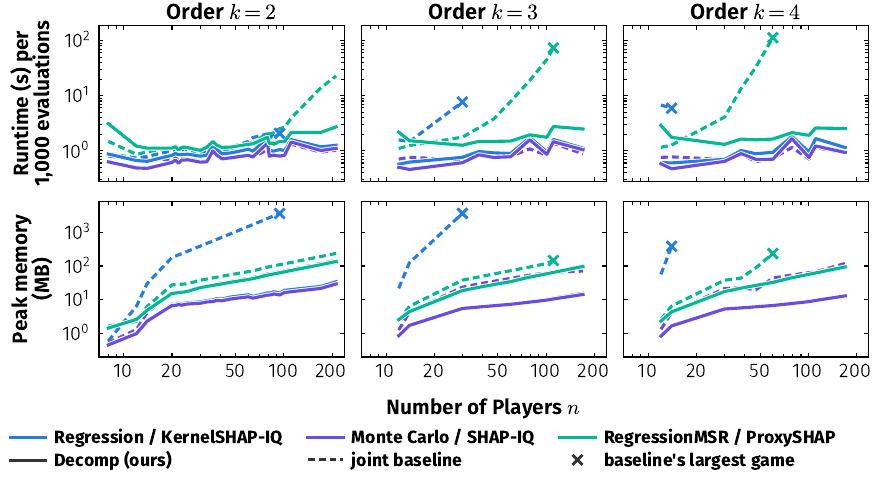}
 \caption{Runtime (top) and peak memory (bottom) of the \texttt{Decomp} estimators (solid) and the joint baselines they replace (dashed) at the largest budget, for growing $\nplayers$ and orders $k=2,3,4$. A cross marks the largest game a baseline completed.
}
    \label{fig:runtime-memory}
\end{figure}

\paragraph{Runtime and Memory.}
Figure~\ref{fig:runtime-memory} reports the runtime and peak memory of the \texttt{Decomp} estimators and the respective joint-interaction baselines across interaction order and number of players.
We find that all \texttt{Decomp} estimators improve runtime and memory allocation compared to the baselines, with the largest improvements in memory for the regression variants.
In particular, the \texttt{Decomp} regression estimators remain applicable as $n$ and $k$ increase, with a fixed budget, whilst the joint baselines do not.
Consequently, the weighted-least-squares estimators benefit the most from decomposition.

\label{sec:exp-runtime}

\section{Conclusion and Future Work}
\label{sec:conclusion}
We introduced a decomposition technique to address the problem of selective interaction approximation, where given interactions are to be estimated.
We showed that any interaction can be expressed as a signed sum of semivalues on sub-games in which interaction players are forced in or out.
This enables the application of any semivalue approximation method onto the sub-games.
We 
investigated the choice of pivot players by viewing it as a set cover problem and proposed a greedy algorithm that often outperforms random selection.
Additionally, we touched upon strategies for sampling coalitions, 
showcasing two extremes that either enable maximal coalition reuse or preserve paired sampling. 
Based on our experimental findings, we conclude that (i) decomposition methods built on regression-based estimators 
achieve superior approximation quality, (ii) the decomposition structure enables memory-efficient approximation, and (iii) the framework is most advantageous when few interactions are selected among many players.
Directions for future work include investigating whether the decomposition benefits from stopping at an intermediate order, as well as combining it with methods that select which interactions matter.


\appendix

\section*{Acknowledgments}
This work has been furthered by the Transregional Collaborative Research Center ``Constructing Explainability'' (TRR 318), which is funded by the Deutsche Forschungsgemeinschaft (DFG, German Research Foundation).

\bigskip

\bibliography{aaai2027}


\input{appendix}

\end{document}

%% file: appendix.tex
\onecolumn

\section{Proofs}
\label{sec:proofs}


We write $\Delta_K^{+j}(S)$ for $\Delta_K(S)$ in $(\mathcal{N}^{-j}, \nu^{+j})$ and $\Delta_K^{-j}(S)$ analogously.

\paragraph{Proposition~\ref{prop:pairwise}.}
\noindent \\
We divide the discrete derivative in the pairwise interaction into two marginal contributions to create two sub-games in which $j$ is forced in and out, respectively.
Together with $w_{n,s}^{(2)} = w_{n-1,s}^{(1)}$ we obtain:
\begin{align*}
    I_{i,j} = & \sum\limits_{S \subseteq \mathcal{N} \setminus \{i,j\}} w_{n,s}^{(2)} \Delta_{ij}(S) \\ 
    = & \sum\limits_{S \subseteq \mathcal{N} \setminus \{i,j\}} w_{n,s}^{(2)} \Delta_i(S \cup \{j\}) - \sum\limits_{S \subseteq \mathcal{N} \setminus \{i,j\}} w_{n,s}^{(2)} \Delta_i(S) \\
    = & \sum\limits_{S \subseteq \mathcal{N}^{-j} \setminus \{i\}} w_{n-1,s}^{(1)} \Delta_i^{+j}(S) - \sum\limits_{S \subseteq \mathcal{N}^{-j} \setminus \{i\}}  w_{n-1,s}^{(1)} \Delta_i^{-j}(S) \\
    = & I_i^{+j} - I_i^{-j} .
\end{align*}
The symmetric identity $I_{i,j} = I_j^{+i} - I_j^{-i}$ follows by exchanging the roles of $i$ and $j$. \qed

\paragraph{Proposition~\ref{prop:recursive}.}
\noindent \\
We divide the discrete derivative of order $k$ into two discrete derivatives of the next lower order $k-1$ to create two sub-games in which $i$ is forced in and forced out, respectively.
Together with $w_{n,s}^{(k)} = w_{n-1,s}^{(k-1)}$ we obtain:
\begin{align*}
    I_K = & \sum\limits_{S \subseteq \mathcal{N} \setminus K} w_{n,s}^{(k)} \Delta_K(S) \\
    = & \sum\limits_{S \subseteq \mathcal{N} \setminus K} w_{n,s}^{(k)} \Delta_{K \setminus \{i\}}(S \cup \{i\}) - \sum\limits_{S \subseteq \mathcal{N} \setminus K} w_{n,s}^{(k)} \Delta_{K \setminus \{i\}}(S) \\
    = & \sum\limits_{S \subseteq \mathcal{N}^{-i} \setminus (K \setminus \{i\})} w_{n-1,s}^{(k-1)} \Delta_{K \setminus \{i\}}^{+i}(S) - \sum\limits_{S \subseteq \mathcal{N}^{-i} \setminus (K \setminus \{i\})} w_{n-1,s}^{(k-1)} \Delta_{K \setminus \{i\}}^{-i}(S) \\
    = & I_{K \setminus \{i\}}^{+i} - I_{K \setminus \{i\}}^{-i} .
\end{align*}
\qed

\paragraph{Theorem~\ref{thm:closed-form}.}
\noindent \\
We prove the statement by induction on $k$. \\
\emph{Base case $k=2$:}
Let $K = \{i,j\}$ without loss of generality.
By using Proposition~\ref{prop:pairwise} we obtain:
\begin{align*}
    I_{ij} = & I_i^{+j} - I_i^{-j} \\
    = & (-1)^{1-|\{j\}|} \cdot I_i^{+j} + (-1)^{1-|\emptyset|} \cdot I_i^{-j} \\
    = & \sum\limits_{T \subseteq \{j\}} (-1)^{1-|T|} \cdot I_i^{+T, -\{j\} \setminus T}
\end{align*}
\noindent \\
\emph{Induction step $K' = K \cup \{j\}$ with $|K'| = k' = k+1$:} By using
Proposition~\ref{prop:recursive} (with pivot player $j$) and the induction hypothesis on $K$ we obtain:
\begin{align*}
    I_{K'} = & I_{K' \setminus j}^{+j} - I_{K' \setminus j}^{-j} \\
    = & I_K^{+j} - I_K^{-j} \\
    = & \sum\limits_{T \subseteq K \setminus \{i\}} (-1)^{k-|T|-1} \cdot I_i^{+T \cup \{j\}, -K \setminus (T \cup \{i\})} - \sum\limits_{T \subseteq K \setminus \{i\}} (-1)^{k-|T|-1} \cdot I_i^{+T, -K \cup \{j\} \setminus (T \cup \{i\})} \\
    = & \sum\limits_{T \subseteq K \setminus \{i\}} (-1)^{|K \cup \{j\}|-|T \cup \{j\}|-1} \cdot I_i^{+T \cup \{j\}, -(K \cup \{j\}) \setminus (T \cup \{i,j\})} 
    - \sum\limits_{T \subseteq K \setminus \{i\}} (-1)^{|K \cup \{j\}|-|T \cup \{j\}|-1} \cdot I_i^{+T,-K \cup \{j\} \setminus (T \cup \{i\})} \\
    = & \sum\limits_{T \subseteq K' \setminus \{i\}, j \in T} (-1)^{k'-|T|-1} \cdot I_i^{+T, -K' \setminus (T \cup \{i\})} + \sum\limits_{T \subseteq K' \setminus \{i\}, j \notin T} (-1)^{k'-|T|-1} \cdot I_i^{+T , -K' \setminus (T \cup \{i\})} \\
    = & \sum\limits_{T \subseteq K' \setminus \{i\}} (-1)^{k'-|T|-1} \cdot I_i^{+T, -K' \setminus (T \cup \{i\})}
\end{align*}
which completes the induction. \qed

\clearpage
\section{Experimental Details}
\label{app:experimental-setup}
\subsection{Datasets}
\label{app:datasets}

We evaluate on \textbf{24 tabular datasets} in two groups (Table~\ref{tab:datasets}).
The first is a suite of \textbf{eight local feature-attribution games}: standard
gradient-boosted-tree explanation benchmarks from SHAP\,/\,\texttt{shapiq} \citep{Lundberg.2017,Muschalik.2024a}, spanning $n=8$ to $101$ features and including two synthetic games
(\textsc{Corrgroups60}, \textsc{IndependentLinear60}) with controlled correlation
structure. The second is \textbf{twelve \mbox{TabArena} datasets}~\citep{Thies.2026,Erickson.2026},
which push the feature count up to $n=170$. For each dataset,
we train a gradient-boosting model and explain its predictions.
We run our benchmarks on the interventional tree game, using a reference distribution with a fixed sub-sample of $50$ training points, as in \citep{Thies.2026}.
Throughout we explain $30$ held-out test instances per dataset and evaluate the top-$10$
interactions by magnitude.

Additionally we consider non-tabular games: a \textbf{TabPFN} tabular foundation model on
\textsc{Bike} ($n=12$) and \textsc{CreditG} ($n=20$), a \textbf{ViT-Base} ImageNet classifier whose players are a
$4\times4$ grid of masked image super-patches ($n=16$), and a \textbf{GIN} graph
neural network on \textsc{Mutagenicity}, where the players are the $n=30$ nodes of
the explained molecule. 
For each game, we have $30$ explained instances, approximate the top-$10$ target interactions, and $20$ budget steps. We refer to Table~\ref{tab:datasets} for an overview.

In Figure~\ref{fig:gap-ratio} and \ref{fig:regime-curves} we consider a selected span of $n=14$ up to $n=101$, namely: \textsc{AdultCensus} ($n=14$), \textsc{BreastCancer} ($n=30$), \textsc{Diabetes130US} ($n=47$), \textsc{Corrgroups60} ($n=60$), \textsc{NHANESI} ($n=79$) and \textsc{CommunitiesAndCrime} ($n=101$).

\begin{table}[t]
\centering
\small
\sisetup{group-separator={,}, group-minimum-digits=4}
\setlength{\tabcolsep}{8pt}
\renewcommand{\arraystretch}{1.08}
\caption{Datasets used in the experiments, split into the eight local
feature-attribution games, the twelve \mbox{TabArena} datasets~\citep{Thies.2026},
and the four non-tree model games of the main paper (TabPFN, ViT, GIN),
each block ordered by the number of features~$n$ (the player count of the
cooperative game; image super-patches for ViT, molecule nodes for the GIN).
\emph{Instances} is the total dataset size; \emph{Classes}
is the number of target classes (``--'' for regression).}
\label{tab:datasets}
\newcommand{\blockrow}[1]{%
  \rowcolor{blockgray}\multicolumn{5}{l}{\rule{0pt}{2.5ex}#1\rule[-0.9ex]{0pt}{0pt}} \\
  \addlinespace[2pt]}
\begin{tabular}{
    l                                
    l                                
    S[table-format=4.0]              
    S[table-format=>7.0]             
    r                                
    }
\toprule
Dataset & Task & {\hfill$n$} & {\hfill Instances} & Classes \\
\midrule
\addlinespace[1pt]
\blockrow{\textbf{Local feature-attribution games} \citep{Muschalik.2024a}}
CaliforniaHousing   & regression     & 8    & 20640    & --   \\
BikeSharing         & regression     & 12   & 17379    & --   \\
AdultCensus         & classification & 14   & 45222    & 2    \\
BreastCancer        & classification & 30   & 569      & 2    \\
Corrgroups60        & regression     & 60   & 1000     & --   \\
IndependentLinear60 & regression     & 60   & 1000     & --   \\
NHANESI             & regression     & 79   & 14264    & --   \\
CommunitiesAndCrime & regression     & 101  & 1994     & --   \\
\addlinespace[3pt]
\blockrow{\textbf{TabArena datasets} \citep{Muschalik.2024a,Erickson.2026}}
StudentsDropout     & classification & 36   & 4424     & 3    \\
Anneal              & classification & 38   & 898      & 5    \\
QsarBiodeg          & classification & 41   & 1054     & 2    \\
Diabetes130US       & classification & 47   & 71518    & 2    \\
Splice              & classification & 60   & 3190     & 3    \\
Bankruptcy          & classification & 64   & 5910     & 2    \\
Superconductivity   & regression     & 81   & 21263    & --   \\
Coil2000            & classification & 85   & 9822     & 2    \\
Naticusdroid        & classification & 86   & 7491     & 2    \\
TaiwaneseBankruptcy & classification & 94   & 6819     & 2    \\
Mic                 & classification & 111  & 1699     & 8    \\
ApsFailure          & classification & 170  & 76000    & 2    \\
\addlinespace[3pt]
\blockrow{\textbf{Non-tree model games} \citep{Thies.2026,Muschalik.2025}}
Bike (TabPFN)       & regression     & 12   & 17379    & --   \\
ImageNet (ViT-Base) & classification & 16   & >1200000 & 1{,}000 \\
CreditG (TabPFN)    & classification & 20  & 1000    & 2 \\
Mutagenicity (GIN)  & classification & 30   & 4337     & 2    \\
\bottomrule
\end{tabular}
\end{table}
\subsection{Models}
\label{app:models}

\paragraph{Gradient-boosted trees (tabular games).}
For each of the $20$ tabular datasets we train an \textsc{XGBoost} model
\citep{Chen.2016} with library-default hyperparameters, using the \texttt{shapiq} benchmark setup \citep{Muschalik.2024a}. 
The value function $\game(S)$ is the model's prediction
with the features outside $S$ marginalized interventionally over the fixed
$50$-point reference sample (Appendix~\ref{app:datasets}), and we obtain the exact ground-truth interactions by applying the \textsc{Interventional TreeSHAP-IQ} algorithm \citep{Thies.2026}.

\paragraph{Graph isomorphism network (Mutagenicity).}
The GNN game uses a pre-trained graph isomorphism network (GIN)
\citep{Xu.2019} taken from \textsc{GraphSHAP-IQ}
\citep{Muschalik.2025}, without any retraining: two GIN convolution layers with
$32$ hidden channels, batch normalization, dropout, node- and graph-level bias
terms, and a jumping-knowledge readout, trained for graph classification on
\textsc{Mutagenicity}. In the induced game the players are the $n=30$ nodes of
the explained molecule; a coalition keeps the member nodes' features and
replaces every absent node's features by the molecule's mean node-feature
vector, and $\game(S)$ is the logit of the molecule's true class. Because a $2$-layer message-passing model can only
couple nodes within each node's $2$-hop neighborhood, the exact ground-truth
SII is computed with \textsc{GraphSHAP-IQ}'s \citep{Muschalik.2025}.

\paragraph{TabPFN (Bike).}
The TabPFN game explains the TabPFN tabular foundation model
\citep{Hollmann.2025} on the \textsc{Bike} regression dataset. The game
instances are the precomputed, fully enumerated ($2^{12}$ coalitions)
local-explanation games shipped with the \texttt{shapiq} benchmark suite
\citep{Muschalik.2024a}.

\paragraph{Vision transformer (ImageNet).}
The image game explains a ViT-Base model \citep{Dosovitskiy.2021}
(\texttt{vit-base-patch32-384}, fine-tuned on ImageNet-1k).
The $n=16$ players are a $4\times4$ grid of image super-patches.
Here, a coalition masks absent super-patches of the input image, and $\game(S)$ is the
predicted probability of the image's class. The $30$ explained
images are precomputed, fully enumerated ($2^{16}$ coalitions) games from
\texttt{shapiq}, and the exact ground truth is obtained by
direct enumeration.

\subsection{Evaluation Metrics}
\label{app:metrics}

\paragraph{Normalized mean squared error (NMSE).}
Our primary measure of approximation quality is the mean squared error over the
target set $\targets$, normalized by the mean squared magnitude of the exact
ground-truth interactions:
\begin{equation*}
    \operatorname{NMSE}\big(\hat\sv\big)
    := \frac{\sum_{K \in \targets} \big(\hat\sv_K - \sv_K\big)^2}
            {\sum_{K \in \targets} \sv_K^2} \, ,
\end{equation*}
where $\sv_K$ is the exact SII of target $K$ and $\hat\sv_K$ its
estimate. 
We obtain the ground-truth estimates for the tree games via \textsc{Interventional TreeSHAP-IQ} \citep{Thies.2026} and for the non-tree games via exhaustive enumeration.
The normalization makes the metric scale-invariant, so that
(i) values are comparable across the panels of one figure, and (ii) the mean
over the $30$ explained instances is not dominated by the few instances with the
largest interaction scale. Per game and budget, we report the mean NMSE over the $30$
explained instances together with its standard error of the mean (SEM).

\paragraph{NMSE ratio.}
For overall analysis of the better approach (approximating all interactions or only selected ones) we compute the NMSE ratio between the best baseline and \emph{Decomp-}method.
Values above $1$ indicate that the decomposition is better, whilst values lower than one favor the baseline.

\paragraph{Runtime and peak memory.}
We measure runtime by single-core wall-clock time on a full approximation call.
With peak memory, we measure the maximum memory allocation in Python during approximation (using \texttt{tracemalloc}).
We also adjust Monte Carlo baselines accordingly to account for runtime savings from only approximating the target interactions (see Appendix~\ref{app:baselines}).

\subsection{Computational Resources}
All approximation runs are \textbf{single-CPU} (Intel(R) Xeon(R) Platinum 8380) and have up to 7 GB of RAM.
Each approximation run loops internally over the $30$ explained instances and
$20$ logarithmically spaced budgets. The exact interventional
ground truth (SII/BII via \textsc{Interventional TreeSHAP-IQ}) \citep{Thies.2026} is precomputed once per dataset and cached. Per-task wall-clock
ranges from seconds on the smallest games to several hours on the widest games, and the
exact regression baselines.

\subsection{Baselines}
\label{app:baselines}
We compare against five joint interaction-index estimators provided by the
\texttt{shapiq} library \citep{Muschalik.2024a}: \textsc{KernelSHAP-IQ} \citep{Fumagalli.2024}, \textsc{SHAP-IQ} \citep{Fumagalli.2023}, \textsc{SVARM-IQ} \citep{Kolpaczki.2024b},
\textsc{ProxySHAP} \citep{Thies.2026} and \textsc{ProxySPEX} \citep{Butler.2025}, each given the same coalition budget as the
Selection estimators. \textsc{KernelSHAP-IQ} and \textsc{SVARM-IQ} are
skipped on the largest games ($n>100$ and $n>50$ respectively), where their dense
regression / stratified sampling is infeasible.

\clearpage

\section{Sampling-Strategy Ablation}
\label{app:sampling-ablation}
\label{sec:strategy-ablation}

\begin{table}[t]
\centering
\small
\setlength{\tabcolsep}{4pt}
\caption{Geometric-mean NMSE of every sampling strategy per estimator, pooled over the local feature-attribution and TabArena
datasets of Table~\ref{tab:datasets}, using the greedy pivot selection algorithm (Algorithm~\ref{alg:greedy-pivot-selection}). The best strategy is marked in bold, and ShaplEIG and PolySHAP are only run on games with $n \le 32$, due to their high runtime.
}
\label{tab:best-strategy}
\resizebox{\textwidth}{!}{
\begin{tabular}{lcccccccc}
\toprule
 & \multicolumn{8}{c}{\texttt{Decomp} estimator} \\
\cmidrule(l){2-9}
 & \texttt{KernelSHAP} & \texttt{LeverageSHAP} & \texttt{SVARM} & \texttt{MonteCarlo} & \texttt{RegressionMSR} & \texttt{PolySHAP-deg3} & \texttt{OddSHAP} & \texttt{ShaplEIG} \\
\textit{Datasets} & \textit{20} & \textit{20} & \textit{20} & \textit{20} & \textit{20} & \textit{4} & \textit{20} & \textit{4} \\ 
\textit{Chosen Strategy} & Per-target & Per-target & Clustered & Per-target & Global & Clustered & Per-target & Global\\
\midrule
Global & 0.0374 & 0.0374 & 0.3290 & 0.8175 & \textbf{0.0331} & 0.0102 & -- & \textbf{0.0016} \\
Per-target & \textbf{0.0023} & \textbf{0.0019} & 0.0973 & \textbf{0.0917} & 0.0437 & 0.0087 & \textbf{0.0262} & 0.0571 \\
Max-sharing & 0.0104 & 0.0094 & 0.0736 & 0.4320 & 0.0766 & 0.0047 & 0.1623 & -- \\
Clustered & 0.0029 & 0.0026 & \textbf{0.0596} & 0.4363 & 0.0467 & \textbf{0.0047} & 0.0890 & -- \\
\bottomrule
\end{tabular}
}
\end{table}

The Decomposition techniques require a budget to be distributed among the subproblems, since each game is solved using an off-the-shelf Shapley-value approximator. Intuitively, one can think of sampling once and then distributing the coalitions to the appropriate subgames, or letting each approximator sample its own coalitions, while we also identify intermediate strategies below. The former can be viewed as the best sharing approach, whilst the latter as the least. On the other hand, using a shared pool breaks the paired-sampling strategy, known to greatly improve the approximation quality of many approximators \citep{Covert.2021,Fumagalli.2026b,Fumagalli.2026a}.

To investigate which sampling strategy works best for which approximators, we ablate each strategy with each decomposition method (see Table~\ref{tab:best-strategy}). Recall that each target interaction $K$ has a \emph{read-out} player $v_K$, while the remaining  $P_K = K\setminus\{v_K\}$ are \emph{forced} in or out to build the shifted sub-game. The remaining players we denote as \emph{spectators}.
Note that all $P_K$ members must be enumerated exhaustively, while read-out and spectator players can be sampled. We then consider four approximator-agnostic sampling strategies:

\begin{itemize}
  \item \textbf{Global (A).} A single coalition sample over all $n$ players is
  drawn once and sliced/shifted per sub-game. Maximal evaluation sharing, but it
  breaks the paired structure within each sub-game.
  \item \textbf{Per-target (B).} A fresh paired sample is drawn on each reduced
  game $N\setminus P_K$ with $P_K$ enumerated. Full pairing per target, but no
  sharing across targets, so the budget is split.
  \item \textbf{Max-sharing (C).} One paired sample over the free players
  $N\setminus P$ is shared across all targets while the forced union
  $P=\bigcup_K P_K$ is enumerated jointly, choosing the read-out assignment that
  minimizes $|P|$. Restores cross-target sharing and treats the forced dimension
  exactly; cost grows as ${\approx}\,B\cdot 2^{|P|}$, so it is viable only for
  small $|P|$.
  \item \textbf{Clustered (D).} Targets are partitioned into player-disjoint
  clusters and Max-sharing is run within each, interpolating between (B) and (C).
\end{itemize}

For OddSHAP, we do not consider the global (A) variant, which, whilst in principle possible, requires the paired sampling structure. As such, we only benchmark (B)--(D).
In the case of ShaplEIG, which uses Bayesian experimental design to adaptively select the next coalition to sample, we cannot use \emph{Max-sharing}\,/\,\emph{Clustered} batches or share a fixed sample, as in the other approaches. We recover a global strategy by fitting a single Gaussian process on the full game and dispatching its shared sample to every sub-game, while in per-target we have $2^{\lvert P\rvert}$ \emph{independent} GPs per sub-game. Due to the GP's cubic-fitting complexity, we restrict the number of coalition evaluations to at most $500$.

We choose the best strategy based on Table~\ref{tab:best-strategy}, computing the geometric mean NMSE across all considered datasets. Note that we often find that per-target is the best working approach, which is also a sensible default, as it is (a) cheap to obtain and implement and (b) keeps the strongest paired structure of the sampled coalitions.

\clearpage
\section{Pivot Player Selection}
\subsection{Random Pivot Selection versus Greedy Selection}
\label{app:greedy-selection}

\begin{figure*}[t]
    \centering
    \includegraphics[width=\textwidth]{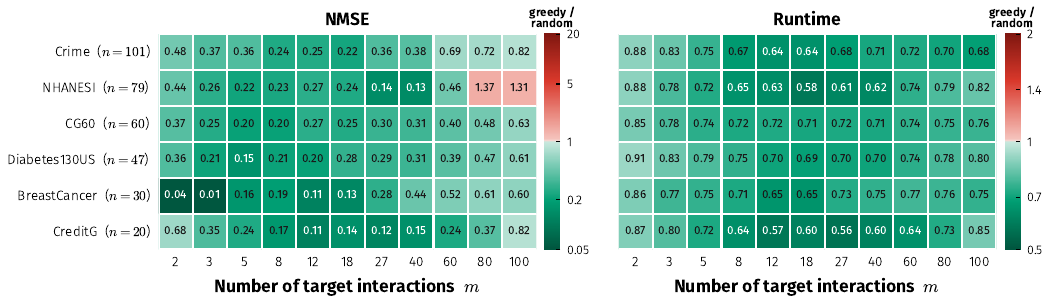}
    \caption{Greedy versus random pivot selection for every combination of dataset
    (rows, by the number of features $n$) and number of target interactions $m$
    (columns). Each cell is the ratio greedy/random as a geometric mean over the six
    Decomp estimators and the budgets of $1000$, $5000$ and $10000$ evaluations:
    green means greedy is better (ratio below $1$), red means random is better. The
    color scales are logarithmic and differ between the panels. \emph{Left:}
    approximation error (MSE over the target interactions). \emph{Right:} runtime; greedy is faster in all $66$. }
    \label{fig:pivot-heatmap}
\end{figure*}

The greedy drop-one set cover (Algorithm~\ref{alg:greedy-pivot-selection}) assigns
each target interaction a pivot so that as many targets as possible share the same
pivot player, minimizing the number $\lvert P\rvert$ of distinct pivots and thus also the number of sub-games that must be solved.
pivot player, minimizing the number $\lvert P\rvert$ of distinct pivots and thus also the number of sub-games that must be solved.
pivot player, minimizing the number $\lvert P\rvert$ of distinct pivots and thus also the number of sub-games that must be solved.
We ablate this choice by drawing each target's pivot uniformly at random instead.

We compare the two rules on six datasets in Figure~\ref{fig:pivot-heatmap}, with feature counts $n$ spanning $20$ to $101$, sweeping target counts from $m=2$ to $100$.
We report the geometric mean over an evaluation budget of 1,000, 5,000 and 10,000 for both greedy and random with respect to runtime and NMSE.
Almost everywhere, Greedy dominates the random rule across the datasets, attaining both lower NMSE whilst being much faster.
Its error is
$0.36$ of the random rule's on average, and its runtime $0.73$,
since it solves fewer sub-games. The error gain is largest for $8 \leq m \leq 40$
targets, where the ratio is mostly between $0.1$ and $0.3$, and it narrows as $m$
grows: once nearly every player must serve as a pivot, the two rules coincide.
Both combinations in which random is more accurate lie on \textsc{NHANES} at $m \geq 80$, with ratios of 1.31 and 1.37.

\begin{figure*}[t]
    \centering
    \includegraphics[width=\textwidth]{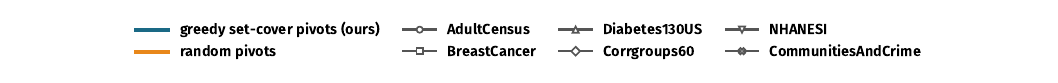}\\[-0.5ex]
    \includegraphics[width=\textwidth]{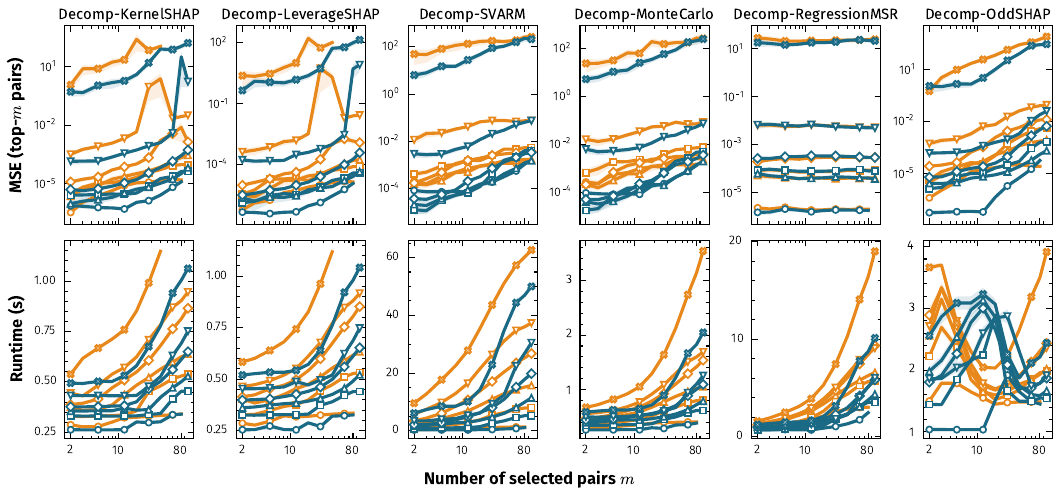}
    \caption{
    Greedy versus random for each estimator individually, across six datasets.
    Each marker encodes a dataset. We consider a fixed budget of $5000$ evaluations and report the mean $\pm$ standard error over $3$ repetitions and $10$ explained points.
    Greedy is lower for five of the six estimators and leads $95$--$100\%$ of the swept cells. 
    Notably, estimators such as Decomp-OddSHAP and Decomp-MonteCarlo benefit from fewer sub-games, thereby increasing the number of coalitions in each sub-game and improving approximation quality.
    Decomp-RegressionMSR, relying on a global surrogate, gains less from greedy (mostly ties). \emph{Bottom:} runtime. Greedy is faster for
    \emph{every} estimator, since it solves fewer sub-games.}
    \label{fig:pivot-ablation}
\end{figure*}

Figure~\ref{fig:pivot-ablation} decomposes the same effect by estimator, showing the
two rules' absolute error and runtime curves on each of the six datasets rather than
their ratio, so it is visible where the gain comes from and which estimator departs
from the pattern.

\subsection{Implementation Details on Greedy Algorithm}
\label{app:greedy-algorithm}
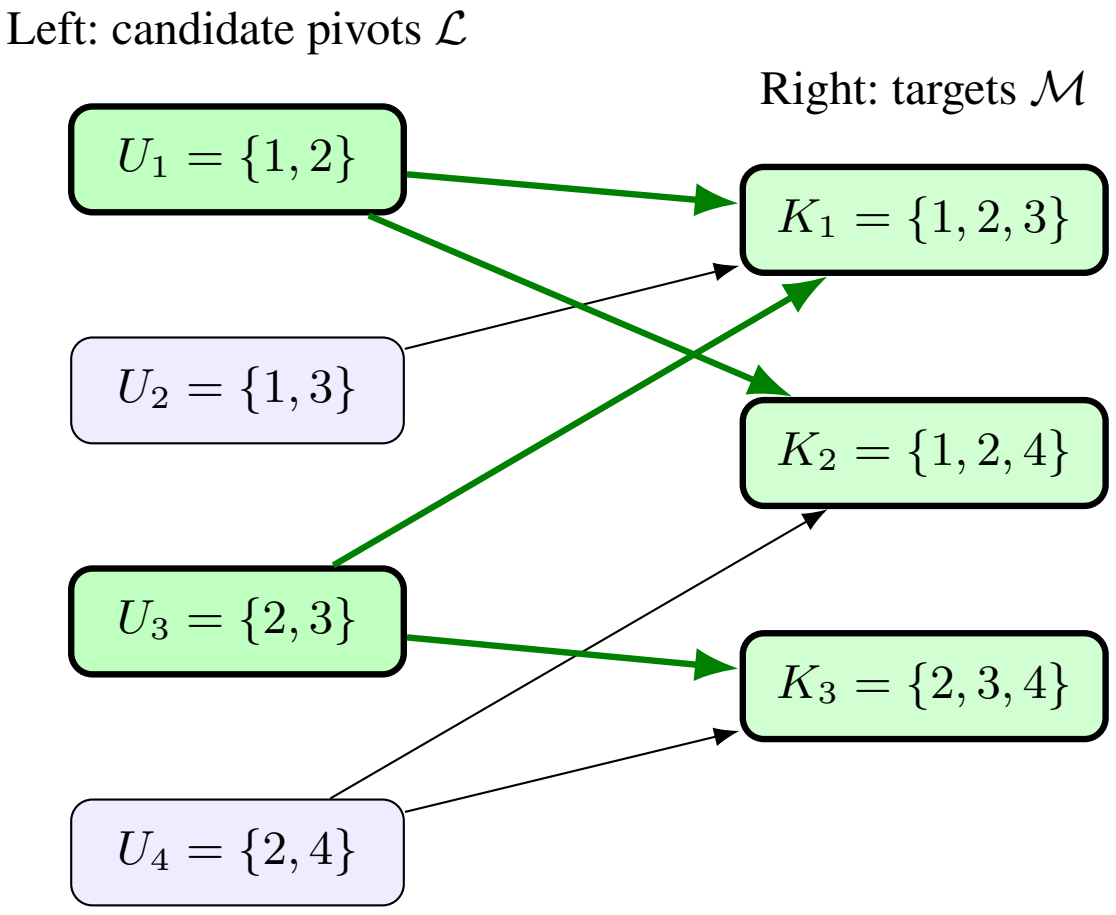
\begin{figure}[t]
    \centering
    \begin{tikzpicture}[
        >=Latex,
        node distance=8mm and 22mm,
        every node/.style={font=\small},
        lnode/.style={draw, rounded corners, minimum width=22mm, minimum height=7mm, fill=blue!7},
        lnodeSel/.style={draw, very thick, rounded corners, minimum width=22mm, minimum height=7mm, fill=green!25},
        rnode/.style={draw, rounded corners, minimum width=24mm, minimum height=7mm, fill=orange!12},
        rnodeCov/.style={draw, very thick, rounded corners, minimum width=24mm, minimum height=7mm, fill=green!18}
    ]
        \node[lnodeSel] (u1) {$U_1=\{1,2\}$};
        \node[lnode, below=of u1] (u2) {$U_2=\{1,3\}$};
        \node[lnodeSel, below=of u2] (u3) {$U_3=\{2,3\}$};
        \node[lnode, below=of u3] (u4) {$U_4=\{2,4\}$};

        \node[rnodeCov, right=of u1, yshift=-4mm] (k1) {$K_1=\{1,2,3\}$};
        \node[rnodeCov, below=of k1] (k2) {$K_2=\{1,2,4\}$};
        \node[rnodeCov, below=of k2] (k3) {$K_3=\{2,3,4\}$};

        \draw[->, very thick, green!50!black] (u1) -- (k1);
        \draw[->] (u2) -- (k1);
        \draw[->, very thick, green!50!black] (u3) -- (k1);

        \draw[->, very thick, green!50!black] (u1) -- (k2);
        \draw[->] (u4) -- (k2);

        \draw[->, very thick, green!50!black] (u3) -- (k3);
        \draw[->] (u4) -- (k3);

        \node[align=center, above=2mm of u1] {Left: candidate pivots $\mathcal{L}$};
        \node[align=center, above=2mm of k1] {Right: targets $\mathcal{M}$};
    \end{tikzpicture}
    \caption{Bipartite set-cover view of pivot selection. An edge $(U,K)$ exists iff $U\subset K$. Dark-green left nodes indicate the selected minimum cover $S^{\star}=\{U_1,U_3\}$; light-green right nodes are the targets covered by this selection (here: all $K_1,K_2,K_3$).}
    \label{fig:pivot-bipartite-coverage}
\end{figure}
Although this graph formalization is conceptually useful, materializing all node pairs would be costly for large target sets. Instead, we leverage the structure of our problem: candidates are generated implicitly via the drop-one rule:
\[
\mathcal{L}
=
\bigcup_{K\in\mathcal{M}}\{K\setminus\{i\}: i\in K\}.
\]
Each target contributes exactly $|K|$ drop-one candidates. After deduplication of equal sets $U$, we need only build an incidence map
\[
\Gamma(U)=\{K\in\mathcal{M}: U\subset K\},
\]
which provides exactly the coverage information that set cover requires without explicitly storing edges.

To understand why this construction works, think of each left candidate $U$ as a reusable computation block, and of $\Gamma(U)$ as the list of target interactions that can reuse this block. In the example of Fig.~\ref{fig:pivot-bipartite-coverage},
\[
\Gamma(U_1)=\{K_1,K_2\},\quad
\Gamma(U_3)=\{K_1,K_3\}.
\]
By selecting $U_1$ we immediately cover two targets ($K_1,K_2$), and by then selecting $U_3$ we additionally cover $K_3$. After these two picks, every target is covered, i.e., $S^{\star}=\{U_1,U_3\}$ is a full cover.
The key insight is that once we know the incidence lists $\Gamma(U)$, we can evaluate any selection $S\subseteq\mathcal{L}$ purely via unions of these lists,
\[
\mathrm{Cov}(S)=\bigcup_{U\in S}\Gamma(U).
\]
No explicit bipartite graph object is required in implementation; the incidence map already contains exactly the coverage information that set cover needs.

\noindent
In practice, we compute the incidence map via three steps: (1) generate all drop-one candidates $U=K\setminus\{i\}$ for every $K\in\mathcal{T}$ and deduplicate them; (2) build $\Gamma(U)$ by adding the current target $K$ to every candidate generated from $K$; and (3) run greedy selection directly on $\Gamma$, choosing at each step the candidate with largest marginal gain $|\Gamma(U)\cap\mathcal{U}|$, where $\mathcal{U}$ is the uncovered target set. This approach stores only sparse adjacency lists (incidences) rather than all possible left-right node pairs, making it practical even for moderately large target sets.

\clearpage
\section{Further Results}
\label{app:exp-further-results}
\subsection{Shapley Interaction Index}
\label{sec:exp-quality-full}
\begin{figure}[t]
    \centering
    \includegraphics[width=\textwidth]{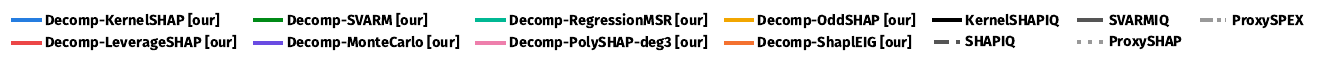}\\[-1ex]
    \includegraphics[width=\textwidth]{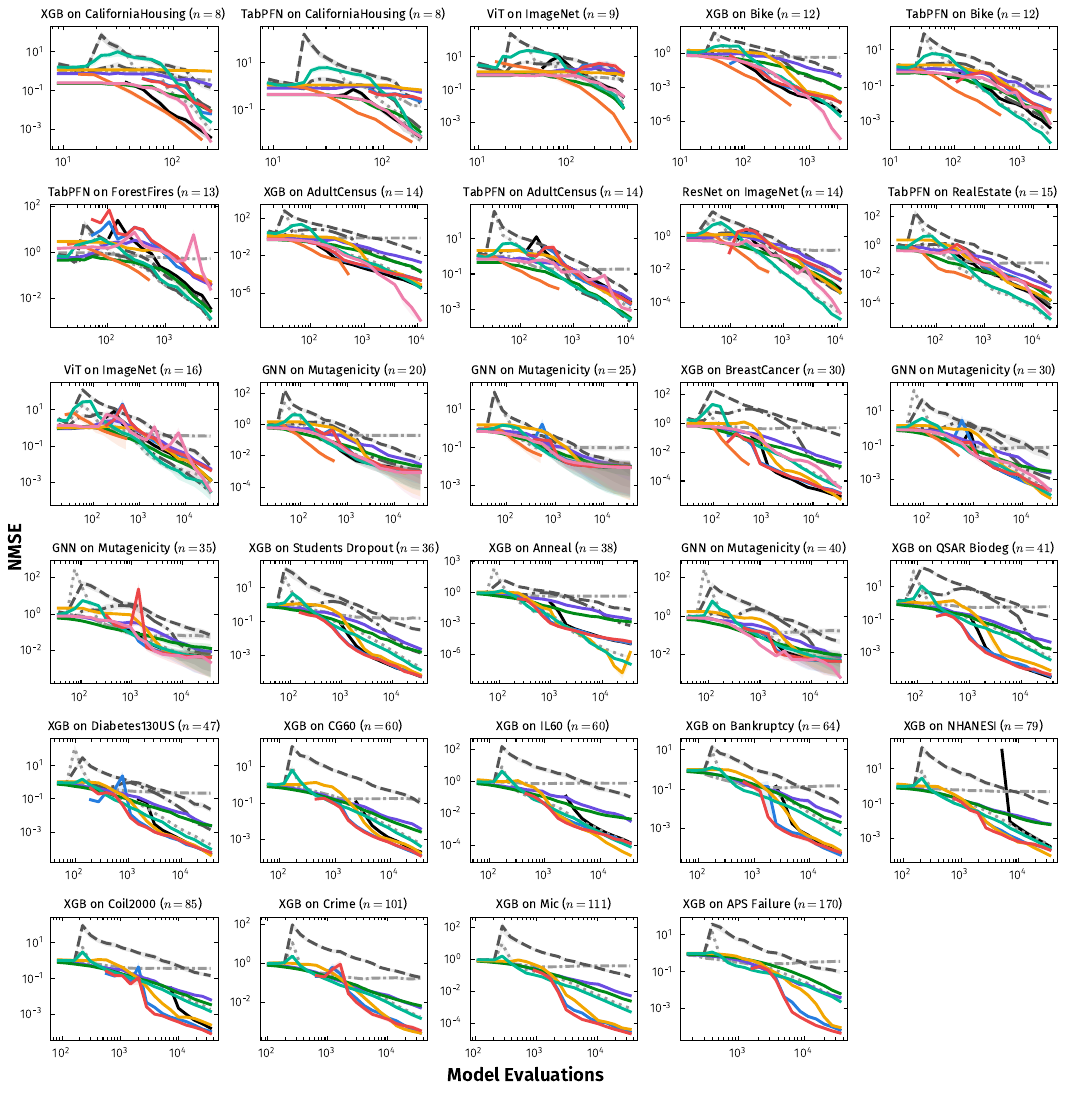}
    \caption{Shapley interaction index (SII) of order $k=2$: top-$K$ NMSE versus the number of model
    evaluations, on the datasets of Table~\ref{tab:datasets} in order of increasing
    player count $n$.}
    \label{fig:sii-grid}
\end{figure}

\begin{figure}[t]
    \centering
    \includegraphics[width=\textwidth]{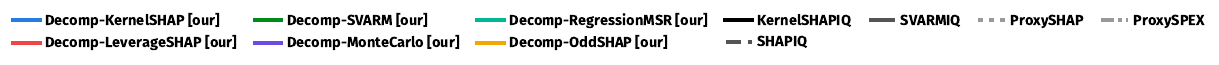}\\[-1ex]
    \includegraphics[width=\textwidth]{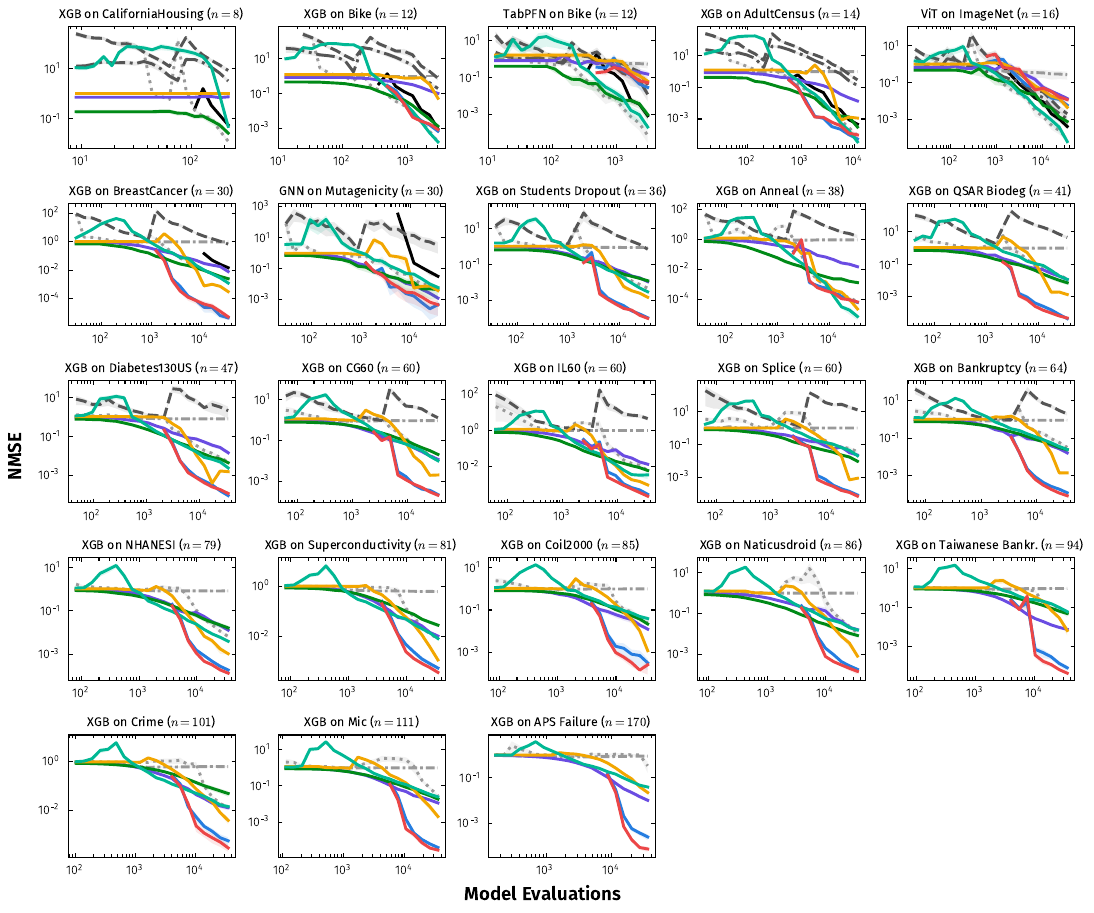}
    \caption{Shapley interaction index (SII) of order $k=3$: top-$K$ NMSE versus the number of model
    evaluations, on the datasets of Table~\ref{tab:datasets} in order of increasing
    player count $n$.}
    \label{fig:sii-grid-order3}
\end{figure}

\begin{figure}[t]
    \centering
    \includegraphics[width=\textwidth]{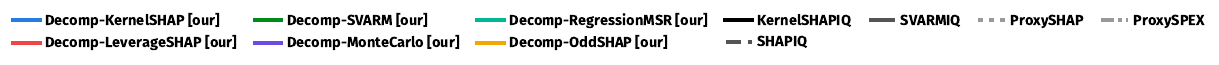}\\[-1ex]
    \includegraphics[width=\textwidth]{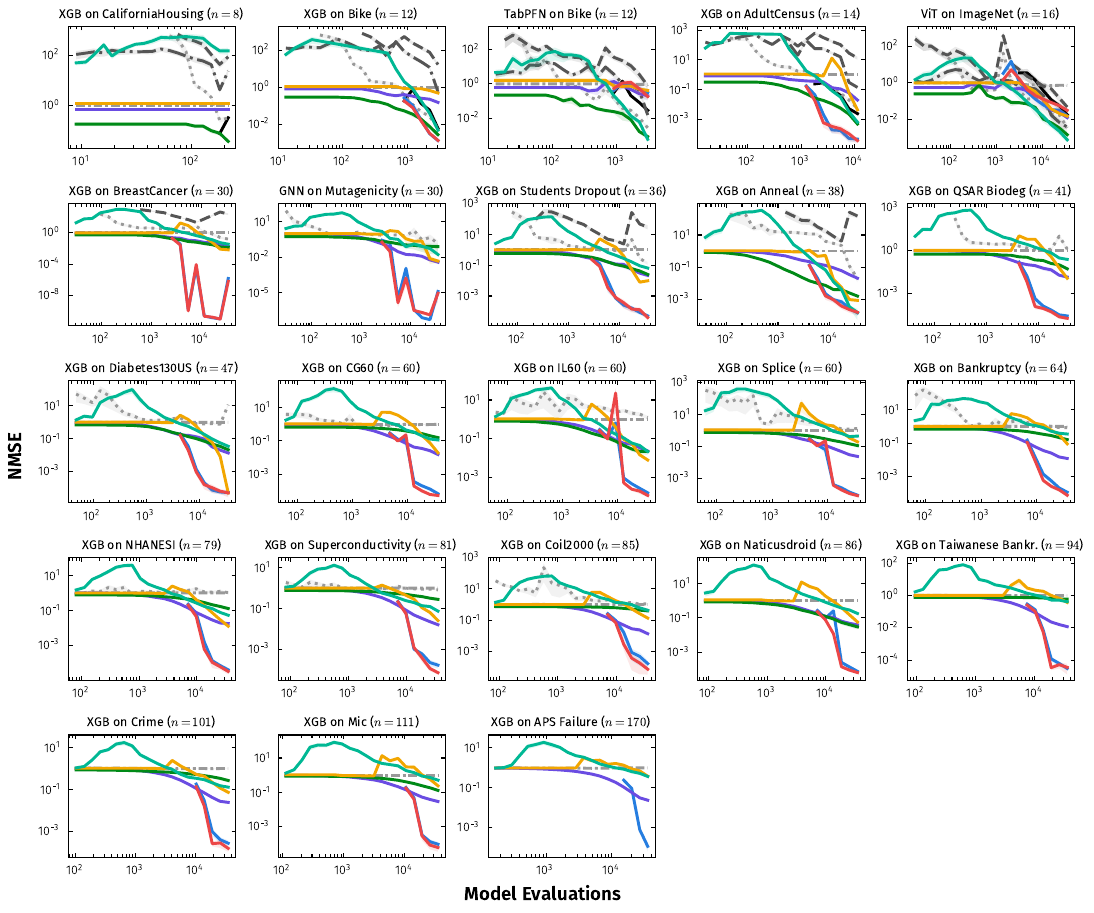}
    \caption{Shapley interaction index (SII) of order $k=4$: top-$K$ NMSE versus the number of model
    evaluations, on the datasets of Table~\ref{tab:datasets} in order of increasing
    player count $n$.}
    \label{fig:sii-grid-order4}
\end{figure}

Figure~\ref{fig:budget-nmse-grid} reports approximation quality on five representative
games. Figures~\ref{fig:sii-grid}, \ref{fig:sii-grid-order3}
and~\ref{fig:sii-grid-order4} extend this to all datasets of
Table~\ref{tab:datasets} for the interaction orders $k=2$, $3$ and $4$, ordered by
player count $n$. 
We find a consistent trend across the entire range of datasets: at lower player counts, the joint baselines remain competitive, but as $n$ grows, the \texttt{Decomp-} estimators increasingly outperform the baselines, with regression-based ones outperforming the others.
This trend becomes increasingly dominant as the interaction order $k$ increases.

\subsection{Banzhaf Interaction Index}
\label{sec:other-indices}
The Selection decomposition is not specific to the Shapley interaction index. The
recursion $\phi_{i,j}=\phi_i(\nu^{+j})-\phi_i(\nu^{-j})$ produces the \emph{cardinal
Banzhaf interaction index} (BII) whenever the base attribution estimator computes the
Banzhaf value in place of the Shapley value, the only change is the coalition weight
$\pweight_{n,s}^{(k)} = \frac{1}{2^{\nplayers-k}}$ instead of the Shapley weight.

\paragraph{Setup.} The Banzhaf-capable Selection estimators are \textsc{Decomp-SVARMIQ},
\textsc{Decomp-MonteCarlo} and \textsc{Decomp-ProxySHAP}; \textsc{KernelSHAP}/%
\textsc{LeverageSHAP} compute only the Shapley value and the WLS-based
\textsc{OddSHAP}/\textsc{PolySHAP} bake in the Shapley kernel, so they have no native
Banzhaf weighting. The joint interaction baselines are \textsc{SHAPIQ},
\textsc{SVARMIQ}, \textsc{ProxySHAP} and \textsc{ProxySPEX}. Ground truth is the exact
interventional BII (\textsc{TreeSHAP-IQ}). As in the main text each Selection method is
collapsed to its single best sampling strategy, recomputed \emph{under the BII} by
lowest mean rank: this selects \emph{Clustered} for all three estimators---distinct
from the SII picks in Table~\ref{tab:best-strategy} (where MonteCarlo prefers
Per-target and ProxySHAP prefers Global).

\begin{figure}[t]
    \centering
    \includegraphics[width=\textwidth]{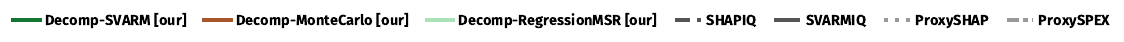}\\[-1ex]
    \includegraphics[width=\textwidth]{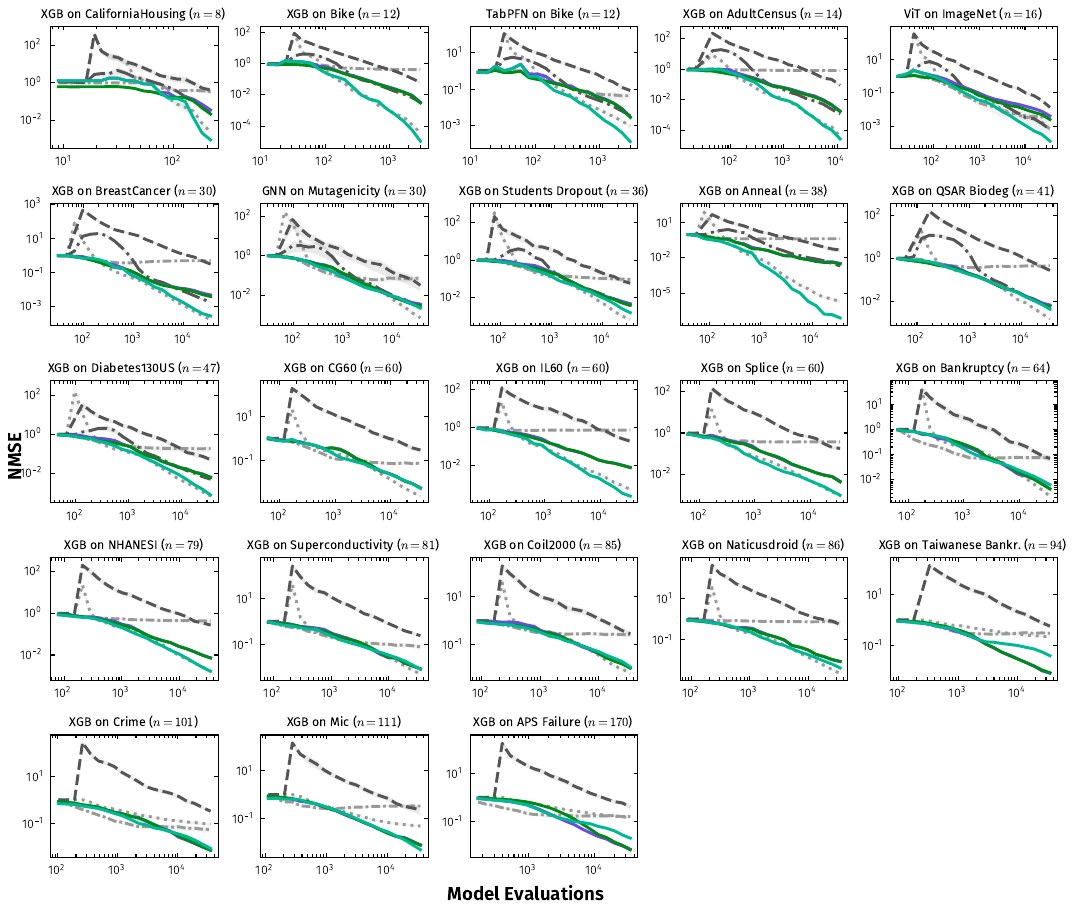}
    \caption{Banzhaf interaction index (BII): top-$K$ NMSE versus the number of model
    evaluations, over 23 games of increasing player count $n$ (the same grid as the SII
    battery, Figure~\ref{fig:sii-grid}).
    Colour identifies the estimator; Selection methods (\emph{Decomp-}, solid) use their
    BII-best \emph{Clustered} strategy, baselines are grey/dashed. Bands are $\pm1$
    standard error. The three widest games ($n\geq1024$) are omitted: their
    ProxySHAP/SVARM families are infeasible and \textsc{ProxySPEX} overflows.}
    \label{fig:banzhaf-grid}
\end{figure}

\begin{figure}[t]
    \centering
    \includegraphics[width=\textwidth]{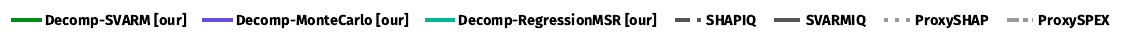}\\[-1ex]
    \includegraphics[width=\textwidth]{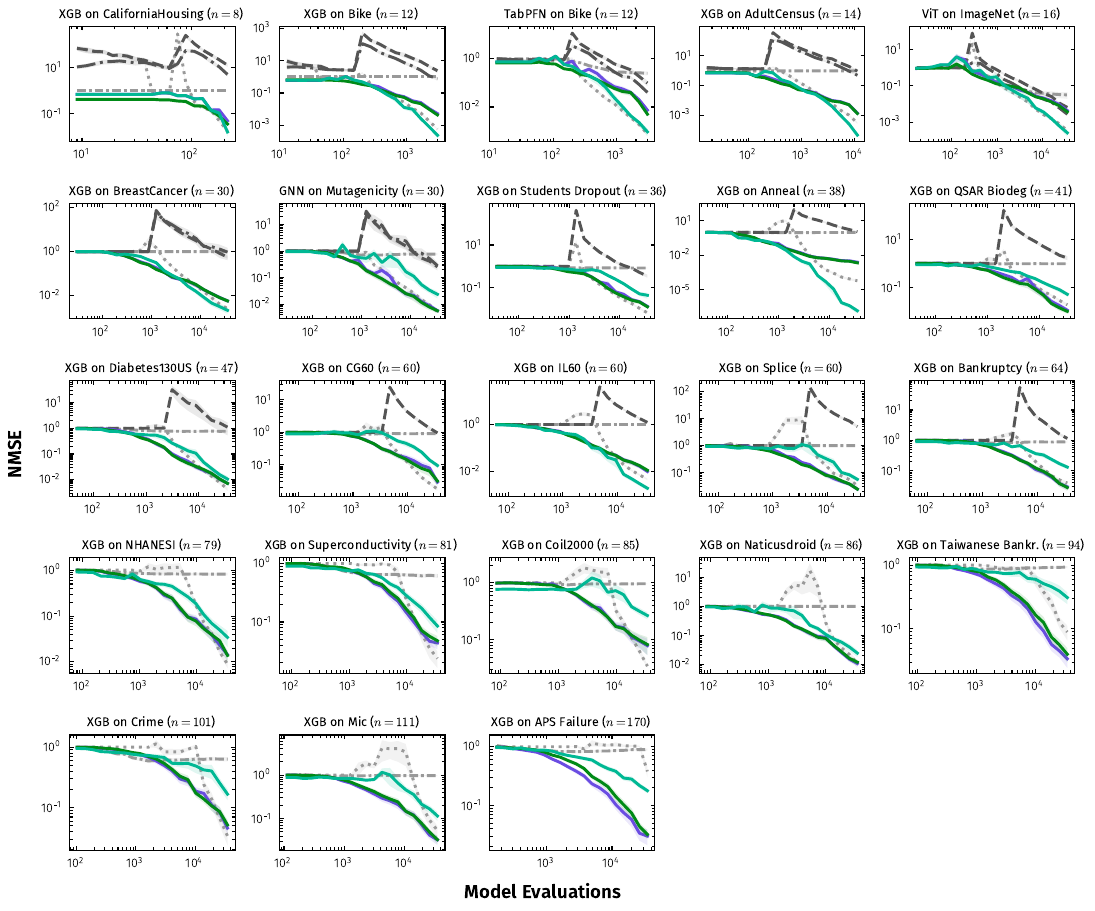}
    \caption{Banzhaf interaction index of order $k=3$: NMSE on the top-$10$
    interactions versus the number of model evaluations, on the 23 datasets of
    Table~\ref{tab:datasets} in order of increasing player count $n$. Styles follow
    Figure~\ref{fig:banzhaf-grid}: each \texttt{Decomp} estimator (solid, coloured)
    uses the \emph{Clustered} strategy, the joint baselines are grey; bands are
    $\pm 1$ standard error. Curves average up to $30$ explained instances; where a
    method did not finish all instances, its curve averages those that did, and
    curves with fewer than three instances are omitted. \texttt{SHAP-IQ} is run for
    $n \leq 64$ and \texttt{SVARM-IQ} for $n \leq 30$; for $n \geq 79$ only
    \texttt{ProxySHAP} (five instances) and \texttt{ProxySPEX} remain as baselines.}
    \label{fig:banzhaf-grid-order3}
\end{figure}

\begin{figure}[t]
    \centering
    \includegraphics[width=\textwidth]{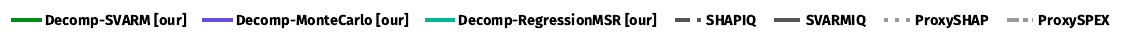}\\[-1ex]
    \includegraphics[width=\textwidth]{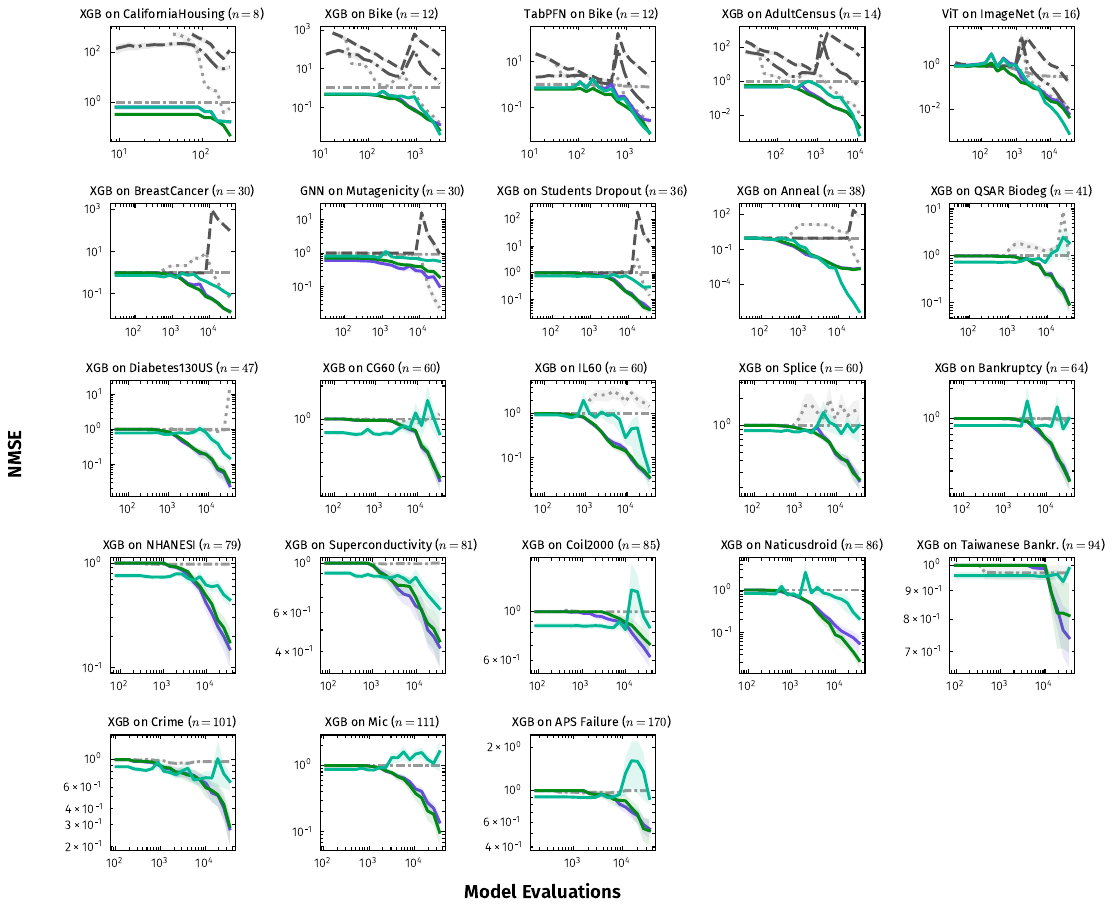}
    \caption{Banzhaf interaction index of order $k=4$: NMSE on the top-$10$
    interactions versus the number of model evaluations, on the 23 datasets of
    Table~\ref{tab:datasets}, with the styles and instance rules of
    Figure~\ref{fig:banzhaf-grid-order3}. \texttt{SHAP-IQ} is run for $n \leq 38$,
    \texttt{SVARM-IQ} for $n \leq 30$ and \texttt{ProxySHAP} for $n \leq 85$ (five
    instances for $n \geq 60$); for $n \geq 86$ only \texttt{ProxySPEX} remains as
    baseline.}
    \label{fig:banzhaf-grid-order4}
\end{figure}

Figure~\ref{fig:banzhaf-grid} shows the same qualitative behaviour as the SII
benchmark: the Selection estimators converge from the first determined budget and
track or beat the joint baselines across the whole player range, confirming that the
decomposition transfers to the Banzhaf index without modification.
Higher-order runs for BII of order $k=3$ and $k=4$ can be found in 
Figures~\ref{fig:banzhaf-grid-order3}
and~\ref{fig:banzhaf-grid-order4}. At about $5000$ model evaluations the best \texttt{Decomp}
estimator is more accurate than the best joint baseline on $20$ of the $23$ datasets for $k=3$ (median factor $2.4$) and on all $23$ for $k=4$ (median factor $1.6$). At the largest budget \texttt{ProxySHAP} catches up for $k=3$, where the decomposition
stays ahead on $13$ datasets, whereas for $k=4$ it is ahead on $22$ datasets with a median factor of $4.2$.